\documentclass[prl,aps,
amsmath,amssymb,
reprint,superscriptaddress,notitlepage,floatfix]{revtex4-2}
\usepackage[english]{babel} %
\usepackage{bbold}
\usepackage{graphicx}%
\usepackage{dcolumn}%
\usepackage{bm}%
\usepackage[utf8]{inputenc}
\usepackage[T1]{fontenc}
\usepackage{braket}
\usepackage{framed}
\usepackage{booktabs}
\usepackage{float}

\usepackage{dsfont}
\usepackage[svgnames]{xcolor} %

\newbox{\bigpicturebox}

\usepackage{csquotes}
\usepackage{hyperref}
\usepackage{bookmark}

\hypersetup{%
  colorlinks=true,
  linkcolor=ForestGreen,
  citecolor=SteelBlue,
  urlcolor=ForestGreen
}

\DeclareMathOperator\Var{Var}
\DeclareMathOperator\Cov{Cov}

\begin{document}

\title{Interspecies Taxis Promotes Diversity}
\author{Giulia Garcia Lorenzana}
\affiliation{NSF-Simons National Institute for Theory and Mathematics in Biology, Chicago IL}

\author{Daniel~S.~Seara}
\affiliation{Mechanical and Industrial Engineering, University of Illinois Chicago, IL 60607, USA}

\author{Vincenzo Vitelli}
\affiliation{James Franck Institute, University of Chicago, Chicago, IL 60637, USA}
\affiliation{Leinweber Institute for Theoretical Physics, University of Chicago, Chicago, IL 60637, USA}

\begin{abstract}
    Many organisms move in direct response to external stimuli, for example by fleeing their predators or chasing their prey.
    How this interspecies taxis shapes the organization and diversity of complex ecosystems remains unclear.
    Here, we address this question using a model combining ecological interactions with directed movement.
    We find that random interspecies taxis can destabilize a homogeneous state and generate dynamical patterns.
    This self-generated spatial heterogeneity allows far more species to coexist than in a homogeneous state, especially if species purposefully move to chase their prey and flee their predators.
    In this diverse dynamical steady state,
    species abundances fluctuate following gamma distributions and Taylor's law, as observed in natural communities.
    Diversity preserving patterns are characterized by dense clusters dominated by a fixed clique of species, surrounded by regions of low density but high diversity.
\end{abstract}

\maketitle

Why are natural ecosystems so bewilderingly diverse?
This has been a key puzzle in theoretical ecology for at least half a century.
In the 1970s, Robert May published his seminal works where, using techniques from random matrix theory, he argued that a community of interacting species should generically be unstable if it is sufficiently large, connected, and heterogeneously interacting~\cite{may1972, may1974}.
While May's work and subsequent generalizations~\cite{allesina2015, grilli2016, grilli_higher-order_2017, rohr_structural_2014} focused on the stability of homogeneous fixed points, it has long been recognized that spatial~\cite{chesson2000, levin1974, loreau2003, loreau2003a, leibold2004, gravel2010, gravel2016, vikrant2022, garcialorenzana2024} or temporal~\cite{chesson_mechanisms_2000, dodorico_biodiversity_2008, lai_noise_2005, jones_dormancy_2024, AlHiyasat2026} fluctuations can rescue diversity by allowing different species to dominate at different places or times.

While such fluctuations are usually imposed externally, they can also arise endogenously \cite{levin_hypothesis_1976}.
For example, chaotic ecological dynamics induce temporal fluctuations
\cite{bunin2017, kessler2015}, arising when the complexity of the ecosystem reaches a threshold related to May's stability bound~\cite{biroli2018a}.
However, in the well-mixed generalized Lotka-Volterra model with random interactions, the chaotic fluctuations drive species abundances to ever-decreasing values~\cite{arnoulxdepirey2024}.
Considering noise or a finite extinction threshold leads then to the extinction of many of the species, and the system  reaches a fixed point~\cite{arnoulxdepirey2025}.
These fluctuation-induced extinctions can be prevented by a spatial structure: in a fully connected network of communities coupled by diffusion, global extinctions can be avoided thanks to asynchronous fluctuations in different communities \cite{roy2020, pearce2020, mahadevan2023}.
However, the precise conditions under which fluctuations remain desynchronized in more realistic, finite dimensional systems are still not fully understood.

For simplicity, spatially-extended ecological models usually assume individuals undergo passive diffusion.
However, many organisms migrate in response to external stimuli, for example towards prey or cooperators and away from predators or competitors~\cite{mittal_motility_2003, raina_chemotaxis_2022}.
We refer to the directed motion of individuals of one species towards or away from individuals of another species as interspecies taxis~\cite{shigesada_spatial_1979, kareiva_swarms_1987, ainseba_reactiondiffusion_2008, lee_pattern_2009, fuest_global_2020}.
At a coarse-grained level, interspecies taxis can be modeled as a density-dependent drift term in a reaction-diffusion equation.
This approach has been used to model multi-component chemical~\cite{Mao2019,shrinivas2021,Parkavousi2025,braz_teixeira_liquid_2024, jacobs_phase_2017, sear_instabilities_2003, agudo-canalejo_active_2019}, biological~\cite{keller_initiation_1970, Potts2019,curatolo_cooperative_2020, dinelli_random_2026}, and social~\cite{zakine2024,seara2025,garnier-brun2025} systems.
It can lead to diverse phenomena such as demixing~\cite{sahoo2025}, pattern formation~\cite{frohoff-hulsmann2021,FrohoffHuelsmann2023}, and traveling states~\cite{you2020,saha2020,Brauns2024,Greve2025}.
In most previous works, density is conserved.
The interplay between taxis and ecological dynamics has only been explored in systems with two or three species \cite{curatolo_cooperative_2020, tsyganov2003, lee_pattern_2009, shigesada_spatial_1979}, even though in diverse microbial systems population dynamics and directed motility can act on comparable timescales \cite{Narla2021,clerc_chemotaxis_2025}.

In this Letter, we study the stability %
of spatially-extended ecosystems in which different species interact not only through their growth rates, but also by fleeing and chasing each other.
To assess the effect of heterogeneity between different species on diversity, we will consider randomly sampled (but possibly correlated) coefficients for both the ecological and the taxis interactions.
We first show that with passive diffusion alone, in one and two spatial dimensions, the ecosystem quickly loses most of its diversity, and eventually reaches a homogeneous fixed point.
Directed motion can instead lead to the formation of
dynamical patterns
with more diversity than possible in the uniform state.

\begin{figure}
    \centering
    \includegraphics[width=\linewidth]{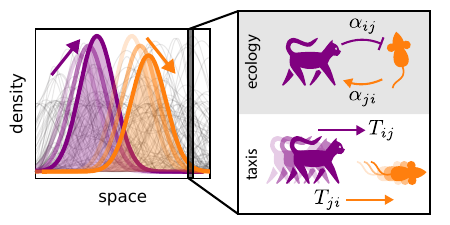}
    \caption{
    \textbf{Schematic of the model.}
    A complex, spatially-extended ecosystem composed of many interacting species interacting via ecological interactions ($\alpha_{ij}$) and interspecies taxis ($T_{ij}$), generating dynamic patterns.
    }
    \label{fig:sketch}
\end{figure}

\textit{The model ---}
We consider the following dynamics for the density $\rho_i$ of each of the $S\gg 1$ species (see Fig. \ref{fig:sketch}):
    \begin{align}
    \label{eq:themodel}
    \begin{split}
        \dot \rho_i = & \rho_i \left(1-\rho_i-\sum_j \alpha_{ij}\rho_j\right) - \nabla \cdot \mathbf{J}_i \\
        \mathbf{J}_i =&  -D_i \nabla\rho_i + \rho_i \mathbf{v}_i + \Gamma_i \rho_i \nabla^3 \rho_i \\
        \mathbf{v}_i =& -\sum_j T_{ij} \nabla \rho_j
    \end{split}
\end{align}
The densities $\rho_i$ are continuous variables, representing the number of individuals per unit length normalized by some large typical size of the local populations $N_{typ}$.
The continuous approximation
breaks down at small densities, on the scale corresponding to a single individual.
Numerically, we account for this by setting a local extinction threshold: $\rho_i(x, t)<\rho_\text{th}\sim 1/N_{typ}=10^{-6} \to 0$.

The densities evolve according to a generalized Lotka-Volterra dynamics with interspecies ecological interactions parameterized by a matrix with elements $\alpha_{ij}$.
Each matrix element is sampled independently from a Gaussian distribution with mean $\mu_\alpha/S$ and variance $\sigma_\alpha^2/S$.
In our sign convention, $\alpha_{ij} > 0$ implies that $j$ decreases the growth rate of $i$.
In addition, each species passively diffuses with diffusion constant $D_i$, which we assume to be equal for all species.
Finally, each species experiences a density-dependent drift velocity $\mathbf{v}_i$.
This velocity is set by spatial gradients of others' density, parameterized by a matrix with elements $T_{ij}$~\footnote{This form for $\mathbf{v}_i$ is obtained by assuming that each species $i$ assigns a \enquote{utility} to every density composition, $\pi_i(\lbrace \rho_j \rbrace)$, and moves up gradients of that utility function (see EM).
If the utility functions do not obey the relation $\partial \pi_i / \partial \rho_j = \partial \pi_j / \partial \rho_i$ for all $i$ and $j$, the utility functions are said to be incompatible and lead to non-reciprocal taxis interactions~\cite{seara2025}.}.
We will refer to $T_{ij}$ as \textit{tactic} interactions, i.e. interactions through taxis.
Similarly to the ecological interactions, each $T_{ij}$ is sampled independently from a Gaussian distribution with mean $\mu_T/S$ and variance $\sigma_T^2/S$.

We allow for correlations between $\alpha_{ij}$ and $T_{ij}$, with a correlation coefficient $-1\leq r\leq 1$.
If $r>0$, species move towards their allies ($\alpha_{ij}<0$) and flee their enemies ($\alpha_{ij}>0$).
This motion is  \textit{adaptive} in the sense that it increases reproductive success \cite{schmitz_predator_2017}.
In the following, we mostly consider opposite elements of the two matrices ($\alpha_{ij}$ and $\alpha_{ji}$, $T_{ij}$ and $T_{ji}$) to be independent, but our results easily generalize to the correlated case (see SM).
The last term of Eq.~\eqref{eq:themodel} regularizes short range fluctuations with a strength $\Gamma_i$ (assumed equal for all species) and naturally arises from a gradient expansion of $\mathbf{J}_i$ (see EM).
A similar regularization was proposed in \cite{curatolo_cooperative_2020}, where they also show that the same role can be played by a spatial nonlocality of the interactions~\cite{zakine2024}.

\textit{DMFT ---}
In the limit of many species, $S\to \infty$, Dynamical Mean Field Theory (DMFT) allows one to obtain an effective dynamics for a single representative species in which all interactions are replaced by a stochastic expression whose statistics self-consistently match those of the densities \cite{crisanti1987, sompolinsky1982, altieri2020, cugliandolo_recent_2024}.
Carrying out this procedure for our model (see SM), we find:
\begin{align}
\label{eq:dmft}
\begin{split}
    \dot \rho=& \rho \left(1-\rho - \left[ \mu_\alpha h +\sigma_\alpha \xi_\alpha \right] \right)+D\nabla^2\rho\\
    &+ \nabla \cdot \left( \rho \nabla \left[ \mu_T  h +  \sigma_T  \xi_T \right] - \Gamma \rho \nabla^3 \rho \right).
\end{split}
\end{align}
In the above, $h(x,t)=\mathbb{E}[ \rho_i(x,t)]$ is the local average density and $\xi_\alpha$ and $\xi_T$ are Gaussian noises with correlations $\langle \xi_\alpha(x, t)\xi_\alpha(x', t')\rangle =\langle \xi_T(x, t)\xi_T(x', t')\rangle = C(x, x', t,t')$, where $C(x, x', t,t') = \mathbb{E}[ \rho_i(x, t)\rho_i(x', t')]$ is the two-point correlation function of the density.
If $\alpha_{ij}$ and $T_{ij}$ are correlated, the two noises are also correlated: $\langle \xi_\alpha(x, t)\xi_T(x', t')\rangle = r C(x, x', t,t')$.
In particular, $\xi_\alpha=\xi_T$ for $r=1$.
We have indicated with $\mathbb{E}[\cdot]$ the average over species, which is equivalent to an average over the random realizations of the interaction matrices.

The DMFT equations admit a uniform fixed point identical to the one found in systems without spatial structure~\cite{bunin2017, olmeda2023, salvatore_patterns_2025}.
This is expected since, in a homogeneous state, gradient terms vanish in Eq.~\eqref{eq:themodel}.
The species densities are distributed according to a truncated Gaussian parametrized by the first two moments of the densities, $h=\mathbb{E}[\rho]$ and $C_\infty=\mathbb{E}[\rho^2]$:
\begin{align}
    \rho=\max \left\{0, 1  - \mu_\alpha h - \sigma_\alpha z \sqrt{C_\infty}\right\},
\end{align}
with $z\sim \mathcal{N}(0,1)$.
We define the fraction of surviving species, or relative species richness, as $\phi= \mathbb{E}[ \theta (\rho)]$ where $\theta(x)$ is the Heaviside function.

To determine the stability of the fixed point, we perturb it with weak, white noise and solve in Fourier space for the amplitude of density fluctuations at linear order.
The fixed point becomes unstable when the amplitude of density fluctuations diverges (see EM).
The first Fourier mode to be destabilized always has frequency $\omega=0$, but it can have either zero or finite inverse wavelength $k$.
Our predictions do not depend on the dimensionality of the space; in the following we will compare them to direct numerical simulations of Eq. \eqref{eq:themodel} in one and two dimensions.

\textit{Only ecology --- }
The case with only ecological interactions ($T_{ij} = 0$) was already reported in \cite{olmeda2023, salvatore_patterns_2025}, which also studied a distinct pattern forming instability due to a nonlocality of the ecological interactions.
In the absence of the tactic interactions, the first mode to be destabilized is always the homogeneous one with $k=0$.
The instability condition is therefore the same as in the well-mixed case, $\sigma_\alpha^c = \sqrt{2}$.
At the critical point, the system is marginally stable, and the species richness and heterogeneity saturate May's bound, $\sigma_\alpha^2 \phi=1$ \cite{may1972, biroli2018a}.

Characterizing what happens in the high heterogeneity phase in an infinite system with no extinction threshold is a challenging task beyond the scope of this work.
Our numerical simulations show that in a 1 or 2-dimensional system much larger than the diffusion lengthscale and considering a small local extinction threshold the system synchronizes and reaches a uniform fixed point \footnote{The situation could be different in the related but distinct model studied in \cite{pearce2020}, in which species are kept in check by antagonistic interactions (\enquote{kill-the-winner} dynamics) rather than self-limitation, and the lack of fixed points of the dynamics makes synchronization more difficult \cite{ghimenti_to_appear}.}, at which May's bound is again saturated, in agreement with recent numerical results for the well-mixed case \cite{biroli_cammarota_to_appear, park_extinction_2026}.
These results also hold for $\Gamma=0$ (Fig.~\ref{fig:sync_LV} in EM).

\textit{Only taxis --- }%
The case without ecological interactions ($\alpha_{ij}=0$) is distinct from previous models~\cite{dinelli_random_2026, shrinivas2021, Parkavousi2025} due to the presence of logistic growth.
In the homogeneous state, all species reach a density $\rho=1$.
This homogeneous solution becomes unstable when $\sigma_T^*=D + 2 \sqrt{\Gamma}$.
The first Fourier mode to be destabilized has $\omega=0$ and $k=\Gamma^{-1/4}$, corresponding to a non-oscillating, patterned instability, also known as a Type I$_s$ instability~\cite{Cross1993}.
These predictions agree with numerical simulations.
Above $\sigma_T^*$, the numerical simulations reach a patterned steady state, in which all species survive, but with an average density strictly smaller than 1 (see SM).
This can be predicted by integrating Eq.~\eqref{eq:themodel} over space, imposing stationarity ($\dot{\rho_i}=0$), and isolating the mean density:
\begin{align}
\label{eq:meanrho_stationary_noEco}
    \langle \rho_i\rangle_x = 1- \frac{\Var_x(\rho_i)}{\langle \rho_i\rangle_x}\leq 1,
\end{align}
where $\langle \rho_i\rangle_x$ and $\Var_x(\rho_i)$ are the mean and the variance over space of $\rho_i(x, t)$.
Patterns give a non-zero $\Var_x(\rho_i)$, strictly decreasing the mean density.

\begin{figure}[htbp]
    \centering
    \includegraphics[width=0.9\linewidth]{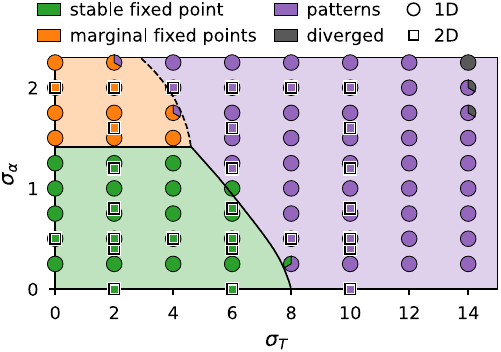}
    \caption{\textbf{Phase diagram for $r=1$.}
    Green: homogeneous fixed point stable.
    Orange: $k=0$ instability.
    Purple: $k>0$ instability.
    Circles and squares are pie charts indicating the fraction of runs that reached a given steady state in numerical simulations of the model, respectively in 1 and 2 dimensions.
    Simulations are categorized according to the following criteria:
    patterns if $\langle|\rho_i-\langle\rho_i\rangle_x|\rangle_{i,x}>10^{-2}$;
    stable (marginal) fixed point if $\langle|\rho_i-\langle\rho_i\rangle_x|\rangle_{i,x}<10^{-2}$ and $\phi\sigma_\alpha^2<0.95$ ($\phi\sigma_\alpha^2>0.95$).}
    \label{fig:stabilitydiag}
\end{figure}
\textit{Ecology and taxis ---}
Finally, we consider the effects of concurrent ecological and tactic interactions.
The homogeneous solution can be destabilized by either a homogeneous or a patterned perturbation, depending on the value of the parameters.
In the following we fix $\mu_\alpha=5$, $\mu_T=0$, $D=1$, $\Gamma=1$ and study the phase diagram as a function of the heterogeneity of the ecological and tactic interactions, $\sigma_\alpha$ and $\sigma_T$, and their correlation $r$.%

Using perturbation theory, we uncover three distinct phases (colors below refer to Fig.~\ref{fig:stabilitydiag}).
At low values of both $\sigma_\alpha$ and $\sigma_T$, the homogeneous solution is stable (green).
At high values of $\sigma_\alpha$ and low values of $\sigma_T$, the most unstable mode is homogeneous (orange).
At high values of both $\sigma_\alpha$ and  $\sigma_T$, the most unstable mode has a finite wavelength (purple).
These theoretical predictions match the steady states that we obtain in numerical simulations of Eq.~\eqref{eq:themodel} in both 1- and 2-dimensions (Fig.~\ref{fig:stabilitydiag}): respectively a unique and homogeneous stable fixed point (green), the convergence to one of many marginally stable uniform fixed points (orange), and a steady state with dynamical patterns (purple; see  pie charts in Fig.~\ref{fig:stabilitydiag} and 2D animations  at \cite{animation_zenodo}).
We note that our computation only rigorously describes the destabilization of the unique, homogeneous fixed point.
Nevertheless, we find that the nature of the fastest growing mode (homogeneous, $k=0$, or patterned, $k > 0$) reliably predicts the steady state that we find numerically, even away from the unique, stable fixed point phase (dashed line).

\begin{figure}[h]
    \centering    \includegraphics[width=0.9\linewidth]{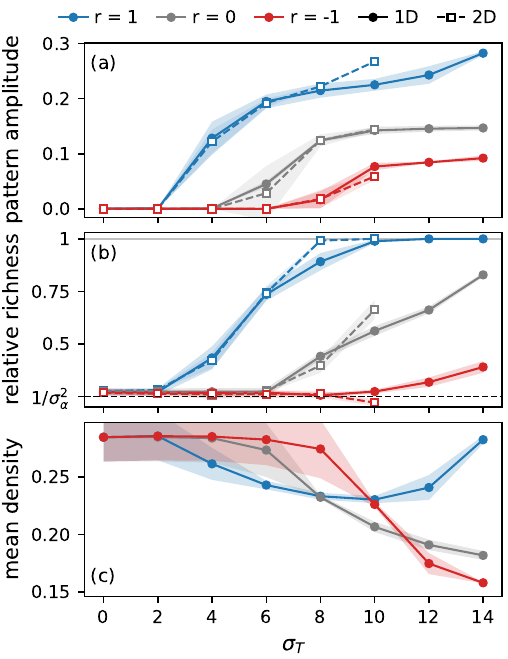}
    \caption{
    \textbf{Phases depend on ecology-taxis correlations.}
    Pattern amplitude $\langle|\rho_i-\langle\rho_i\rangle_x|\rangle_{i,x}$ (a), relative species richness (b) and mean density (c) versus the heterogeneity of tactic interactions $\sigma_T$. $\sigma_\alpha=2$, $S=1000$, $t_{max}=500$.}
    \label{fig:patterns_diversity_vs_sigmad}
\end{figure}

\begin{figure*}[htbp]
    \centering
    \includegraphics[width=\linewidth]{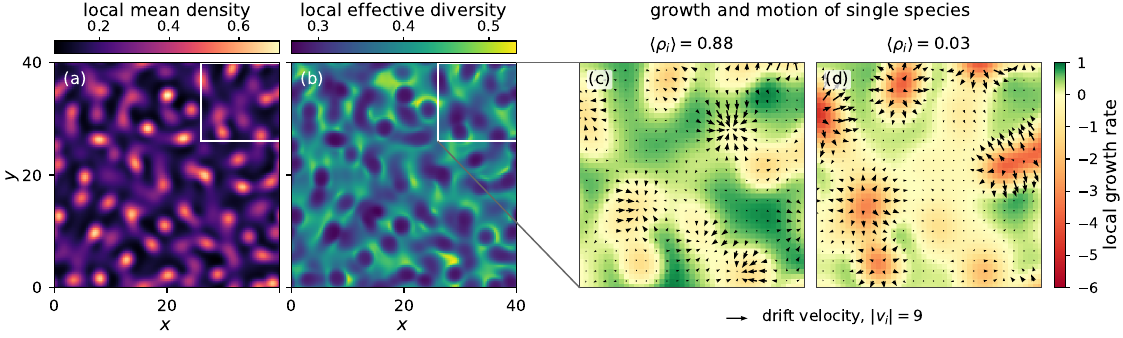}
    \caption{\textbf{Density-diversity correlations.}
    Left: snapshot of the local mean density (a) and local effective diversity (fractional Hill number of order 1) (b). The two patterns are strongly anticorrelated. Right: local growth rate and drift fields of two randomly chosen species among the 50 most (c) and least (d) abundant (but not extinct) ones, in the $14\times14$ region indicated by white frames in (a) and (b). $\sigma_\alpha=2$, $\sigma_T=6$, $r=1$. Here, $dx=0.3125$.}
    \label{fig:meanrhodiv}
\end{figure*}

The onset of patterns is favored by a positive correlation between ecological and tactic interactions.
The value of $\sigma_T$ at which patterns arise monotonically decreases upon increasing $r$ (Fig. \ref{fig:patterns_diversity_vs_sigmad}a).
This is consistent with the observation that a single species growing and moving in a fixed heterogeneous environment forms sharper patterns if it is attracted to regions where it grows well (see EM and Fig.~\ref{fig:steady_state_geff}).
Since the patterns of one species dynamically determine the growth of the others, there is a feedback that facilitates pattern formation for positive $r$.

While pattern formation has a strictly negative effect on the mean density when $\alpha_{ij} = 0$, the presence of both tactic and ecological interactions can lead to a nonmonotonic relationship between the mean density and the tactic variability, $\sigma_T$ (Fig. \ref{fig:patterns_diversity_vs_sigmad}c).
To see why, we again impose stationarity on the spatially averaged densities and find
\begin{align*}
\begin{split}
    \langle \rho_i\rangle_x =  1 - \frac{\Var_x(\rho_i)}{\langle \rho_i\rangle_x}
    - \sum_j \left( \alpha_{ij}\langle \rho_j\rangle_x
    + \frac{\alpha_{ij} \Cov_x(\rho_i, \rho_j)}{\langle \rho_i\rangle_x} \right).
\end{split} \label{eq:space_averaged_stationarity}
\end{align*}
The first two terms are our result from Eq.~\eqref{eq:meanrho_stationary_noEco}.
The third term is also present in well-mixed systems.
The fourth term is new.
It is negative if a species is positively spatially correlated with species that benefit it ($\alpha_{ij}<0$), and positive if it is positively correlated with species that harm it ($\alpha_{ij}>0$).
When species move adaptively ($r>0$) they concentrate where the environment is more favorable to them, and $\sum_j \alpha_{ij} \Cov_x(\rho_i, \rho_j)<0$ for all species.
This term then raises the mean density of every species, compensating the variance penalty and leading to the nonmonotonicity of the mean density in $\sigma_T$.
At large $\sigma_T$, this effect can even allow species to overcome their logistic saturation and experience unbounded growth.
This is similar to a known pathology at large $\sigma_\alpha$ in the well-mixed variant of our model~\cite{bunin2017}.
For $r<0$, the second and fourth terms have the same sign, and patterns can only lower the mean density.
Note that this is a qualitative argument since the mean densities $\langle \rho_j\rangle_x$ of the other species, and which species survive, also change with $\sigma_T$.

These results can be generalized to the case in which opposite elements of the two interaction matrices ($\alpha_{ij}$ and $\alpha_{ji}$, $T_{ij}$ and $T_{ji}$) are correlated (see SM).
As for well-mixed systems, negative correlations, characteristic of predator-prey systems, stabilize the fixed point phase \cite{allesina2012, bunin2016, galla2018}, whereas positive correlations favor the formation of patterns.

\textit{Diversity and the patterned state ---}
The patterned state is always more diverse than the homogeneous one, with a global species richness ($\gamma$-diversity) that can be well above the May bound, even reaching $100\%$ of the species in the pool (Fig. \ref{fig:patterns_diversity_vs_sigmad}b).
Also the local richness ($\alpha$-diversity) and spatial turnover ($\beta$-diversity)~\cite{whittaker1975} increase in the patterned phase (Fig. \ref{fig:1D_maps} in EM): not only are single locations more diverse in patterned vs. homogeneous phases, but also different locations harbor increasingly different species compositions.
While at uniform fixed points species densities concentrate around a characteristic scale (their distribution is a truncated Gaussian in the unique fixed point phase \cite{bunin2017}), in the patterned state they are broadly distributed in log-space (see SM), as observed empirically \cite{mcgill_species_2007, grilli2020, ser-giacomi2018}.
The distributions of densities of single species across space and of the space-averaged densities can be fitted by gamma distributions (a truncated lognormal was reported for the latter in \cite{grilli2020}).
Another macroecological pattern observed in our simulations is Taylor's law \cite{taylor_aggregation_1961, marquet_scaling_2005, AlHiyasat2026}: the variance over space of a species' density is a power law of the mean.
The exponent is $2$ in microbial data \cite{grilli2020}, but between 1 and 2 in other systems \cite{marquet_scaling_2005, anderson_variability_1982}.
In our simulations, the exponent relating the two moments depends on the parameter values, and is typically between 1.3 and 1.7 (SM).

These observations are generic, but the effect of patterns is most apparent for positive $r$.
We therefore focus in the following on the perfectly adaptive case, $r=1$.

At $r=1$, the species-averaged density and the local diversity are not homogeneous in space, with regions of high mean density corresponding to low local diversity (Fig. \ref{fig:meanrhodiv}a-b).
Across clusters separated by both space and time, these high-density, low-diversity regions have a consistent composition that is similar to the composition of fixed points of the well-mixed system (Fig. \ref{fig:composition_barcode}d in EM).
They are dominated by a fixed clique of species that compete less than average with one another~\cite{barbier2021} and, given that ecology and taxis are correlated, attract one another.
Although the composition of this clique is similar between the spatial and well-mixed dynamics, their densities in the spatial clusters are strongly enhanced due to transport from surrounding regions.
Counterintuitively, their densities in the clusters are so high that they are the only spatial locations where their local growth rates are negative (Fig. \ref{fig:meanrhodiv}c).
This overcrowding effect arises because taxis only takes into account gradients of other species, and not of the same one.

Conversely to the dominant clique in high density clusters, most species exist in low-density regions of space, and compositions are more even.
This can be quantified by the fractional Hill number of order 1, $D_1(x)$, a local measure of effective diversity that weighs species by their abundance~\footnote{The fractional Hill number of order 1 is the exponential of the Shannon entropy, divided by the number of species in the pool: $D_1(x) = \exp\left(-\sum_{i=1}^{S} p_i(x)\ln p_i(x)\right) / S$,\\
$p_i(x) = \rho_i(x) / \left(\sum_{j=1}^{S}\rho_j(x) \right)$~\cite{chao_phylogenetic_2016, hill_diversity_1973}.} (see Fig. \ref{fig:meanrhodiv}b;
$D_1(x) = 1$ if all species survive with identical abundances, and $D_1(x) \sim p$ if a fraction $p$ of the species are much more abundant than the others).
Their compositions are also more variable: two low-density sites are much less correlated than two high-density ones.
Weak competitors (species with a low mean density, which would typically go extinct in a well-mixed system) only grow in some of the low-density regions, and they are repelled by clusters (Fig. \ref{fig:meanrhodiv}d).
What allows them to persist is the reduced presence of the dominant species, which are strongly depleted in the low-density regions relative to their typical abundance in a well-mixed equilibrium (Fig. \ref{fig:composition_barcode}c in EM).

In conclusion, in the generalized Lotka-Volterra model considered here, a realistic spatial structure is insufficient to stabilize ecological diversity.
However, interspecies taxis can lead to the formation of dynamic patterns that boost diversity compared to well-mixed systems.
Finally, we show that this effect is especially strong when taxis is adaptive.

\begin{acknowledgments}
    We thank Amer Al-Hiyasat, Ada Altieri, Thibaut Arnoulx de Pirey and Julien Tailleur for fruitful discussions.
    While this manuscript was in preparation, we learned that Giulio Biroli and Chiara Cammarota were studying the fixed points reached by the well-mixed Lotka-Volterra dynamics with an extinction threshold in the high heterogeneity phase; their results agree with ours.
    This research was partly supported by the National Science Foundation through the Center for Living Systems (grant no. 2317138), by grants from the NSF (DMS-2235451) and Simons Foundation (MP-TMPS-00005320) to the NSF-Simons National Institute for Theory and Mathematics in Biology (NITMB) and by grant NSF PHY-2309135 to the Kavli Institute for Theoretical Physics (KITP). Icons by Delapouite and Lorc (game-icons.net), CC BY 3.0, recolored.
\end{acknowledgments}

\bibliography{MyLibrary}

\begin{thebibliography}{96}%
\makeatletter
\providecommand \@ifxundefined [1]{%
 \@ifx{#1\undefined}
}%
\providecommand \@ifnum [1]{%
 \ifnum #1\expandafter \@firstoftwo
 \else \expandafter \@secondoftwo
 \fi
}%
\providecommand \@ifx [1]{%
 \ifx #1\expandafter \@firstoftwo
 \else \expandafter \@secondoftwo
 \fi
}%
\providecommand \natexlab [1]{#1}%
\providecommand \enquote  [1]{``#1''}%
\providecommand \bibnamefont  [1]{#1}%
\providecommand \bibfnamefont [1]{#1}%
\providecommand \citenamefont [1]{#1}%
\providecommand \href@noop [0]{\@secondoftwo}%
\providecommand \href [0]{\begingroup \@sanitize@url \@href}%
\providecommand \@href[1]{\@@startlink{#1}\@@href}%
\providecommand \@@href[1]{\endgroup#1\@@endlink}%
\providecommand \@sanitize@url [0]{\catcode `\\12\catcode `\$12\catcode
  `\&12\catcode `\#12\catcode `\^12\catcode `\_12\catcode `\%12\relax}%
\providecommand \@@startlink[1]{}%
\providecommand \@@endlink[0]{}%
\providecommand \url  [0]{\begingroup\@sanitize@url \@url }%
\providecommand \@url [1]{\endgroup\@href {#1}{\urlprefix }}%
\providecommand \urlprefix  [0]{URL }%
\providecommand \Eprint [0]{\href }%
\providecommand \doibase [0]{https://doi.org/}%
\providecommand \selectlanguage [0]{\@gobble}%
\providecommand \bibinfo  [0]{\@secondoftwo}%
\providecommand \bibfield  [0]{\@secondoftwo}%
\providecommand \translation [1]{[#1]}%
\providecommand \BibitemOpen [0]{}%
\providecommand \bibitemStop [0]{}%
\providecommand \bibitemNoStop [0]{.\EOS\space}%
\providecommand \EOS [0]{\spacefactor3000\relax}%
\providecommand \BibitemShut  [1]{\csname bibitem#1\endcsname}%
\let\auto@bib@innerbib\@empty
\bibitem [{\citenamefont {May}(1972)}]{may1972}%
  \BibitemOpen
  \bibfield  {author} {\bibinfo {author} {\bibfnamefont {R.~M.}\ \bibnamefont
  {May}},\ }\bibfield  {title} {\bibinfo {title} {Will a {{Large Complex
  System}} be {{Stable}}?},\ }\href {https://doi.org/10.1038/238413a0}
  {\bibfield  {journal} {\bibinfo  {journal} {Nature}\ }\textbf {\bibinfo
  {volume} {238}},\ \bibinfo {pages} {413} (\bibinfo {year}
  {1972})}\BibitemShut {NoStop}%
\bibitem [{\citenamefont {May}(1974)}]{may1974}%
  \BibitemOpen
  \bibfield  {author} {\bibinfo {author} {\bibfnamefont {R.~M.}\ \bibnamefont
  {May}},\ }\href {https://doi.org/10.2307/j.ctvs32rq4} {\emph {\bibinfo
  {title} {Stability and {{Complexity}} in {{Model Ecosystems}}}}},\
  Vol.~\bibinfo {volume} {1}\ (\bibinfo  {publisher} {Princeton University
  Press},\ \bibinfo {year} {1974})\ \Eprint {https://arxiv.org/abs/j.ctvs32rq4}
  {j.ctvs32rq4} \BibitemShut {NoStop}%
\bibitem [{\citenamefont {Allesina}\ and\ \citenamefont
  {Tang}(2015)}]{allesina2015}%
  \BibitemOpen
  \bibfield  {author} {\bibinfo {author} {\bibfnamefont {S.}~\bibnamefont
  {Allesina}}\ and\ \bibinfo {author} {\bibfnamefont {S.}~\bibnamefont
  {Tang}},\ }\bibfield  {title} {\bibinfo {title} {The stability--complexity
  relationship at age 40: A random matrix perspective},\ }\href
  {https://doi.org/10.1007/s10144-014-0471-0} {\bibfield  {journal} {\bibinfo
  {journal} {Population Ecology}\ }\textbf {\bibinfo {volume} {57}},\ \bibinfo
  {pages} {63} (\bibinfo {year} {2015})}\BibitemShut {NoStop}%
\bibitem [{\citenamefont {Grilli}\ \emph {et~al.}(2016)\citenamefont {Grilli},
  \citenamefont {Rogers},\ and\ \citenamefont {Allesina}}]{grilli2016}%
  \BibitemOpen
  \bibfield  {author} {\bibinfo {author} {\bibfnamefont {J.}~\bibnamefont
  {Grilli}}, \bibinfo {author} {\bibfnamefont {T.}~\bibnamefont {Rogers}},\
  and\ \bibinfo {author} {\bibfnamefont {S.}~\bibnamefont {Allesina}},\
  }\bibfield  {title} {\bibinfo {title} {Modularity and stability in ecological
  communities},\ }\href {https://doi.org/10.1038/ncomms12031} {\bibfield
  {journal} {\bibinfo  {journal} {Nature Communications}\ }\textbf {\bibinfo
  {volume} {7}},\ \bibinfo {pages} {12031} (\bibinfo {year}
  {2016})}\BibitemShut {NoStop}%
\bibitem [{\citenamefont {Grilli}\ \emph {et~al.}(2017)\citenamefont {Grilli},
  \citenamefont {Barabás}, \citenamefont {Michalska-Smith},\ and\
  \citenamefont {Allesina}}]{grilli_higher-order_2017}%
  \BibitemOpen
  \bibfield  {author} {\bibinfo {author} {\bibfnamefont {J.}~\bibnamefont
  {Grilli}}, \bibinfo {author} {\bibfnamefont {G.}~\bibnamefont {Barabás}},
  \bibinfo {author} {\bibfnamefont {M.~J.}\ \bibnamefont {Michalska-Smith}},\
  and\ \bibinfo {author} {\bibfnamefont {S.}~\bibnamefont {Allesina}},\
  }\bibfield  {title} {\bibinfo {title} {Higher-order interactions stabilize
  dynamics in competitive network models},\ }\href
  {https://doi.org/10.1038/nature23273} {\bibfield  {journal} {\bibinfo
  {journal} {Nature}\ }\textbf {\bibinfo {volume} {548}},\ \bibinfo {pages}
  {210} (\bibinfo {year} {2017})}\BibitemShut {NoStop}%
\bibitem [{\citenamefont {Rohr}\ \emph {et~al.}(2014)\citenamefont {Rohr},
  \citenamefont {Saavedra},\ and\ \citenamefont
  {Bascompte}}]{rohr_structural_2014}%
  \BibitemOpen
  \bibfield  {author} {\bibinfo {author} {\bibfnamefont {R.~P.}\ \bibnamefont
  {Rohr}}, \bibinfo {author} {\bibfnamefont {S.}~\bibnamefont {Saavedra}},\
  and\ \bibinfo {author} {\bibfnamefont {J.}~\bibnamefont {Bascompte}},\
  }\bibfield  {title} {\bibinfo {title} {On the structural stability of
  mutualistic systems},\ }\href {https://doi.org/10.1126/science.1253497}
  {\bibfield  {journal} {\bibinfo  {journal} {Science}\ }\textbf {\bibinfo
  {volume} {345}},\ \bibinfo {pages} {1253497} (\bibinfo {year}
  {2014})}\BibitemShut {NoStop}%
\bibitem [{\citenamefont {Chesson}(2000{\natexlab{a}})}]{chesson2000}%
  \BibitemOpen
  \bibfield  {author} {\bibinfo {author} {\bibfnamefont {P.}~\bibnamefont
  {Chesson}},\ }\bibfield  {title} {\bibinfo {title} {General {{Theory}} of
  {{Competitive Coexistence}} in {{Spatially-Varying Environments}}},\ }\href
  {https://doi.org/10.1006/tpbi.2000.1486} {\bibfield  {journal} {\bibinfo
  {journal} {Theoretical Population Biology}\ }\textbf {\bibinfo {volume}
  {58}},\ \bibinfo {pages} {211} (\bibinfo {year}
  {2000}{\natexlab{a}})}\BibitemShut {NoStop}%
\bibitem [{\citenamefont {Levin}(1974)}]{levin1974}%
  \BibitemOpen
  \bibfield  {author} {\bibinfo {author} {\bibfnamefont {S.~A.}\ \bibnamefont
  {Levin}},\ }\bibfield  {title} {\bibinfo {title} {Dispersion and {{Population
  Interactions}}},\ }\href@noop {} {\bibfield  {journal} {\bibinfo  {journal}
  {The American Naturalist}\ }\textbf {\bibinfo {volume} {108}},\ \bibinfo
  {pages} {207} (\bibinfo {year} {1974})},\ \Eprint
  {https://arxiv.org/abs/2459851} {2459851} \BibitemShut {NoStop}%
\bibitem [{\citenamefont {Loreau}\ \emph
  {et~al.}(2003{\natexlab{a}})\citenamefont {Loreau}, \citenamefont {Mouquet},\
  and\ \citenamefont {Holt}}]{loreau2003}%
  \BibitemOpen
  \bibfield  {author} {\bibinfo {author} {\bibfnamefont {M.}~\bibnamefont
  {Loreau}}, \bibinfo {author} {\bibfnamefont {N.}~\bibnamefont {Mouquet}},\
  and\ \bibinfo {author} {\bibfnamefont {R.~D.}\ \bibnamefont {Holt}},\
  }\bibfield  {title} {\bibinfo {title} {Meta-ecosystems: A theoretical
  framework for a spatial ecosystem ecology},\ }\href
  {https://doi.org/10.1046/j.1461-0248.2003.00483.x} {\bibfield  {journal}
  {\bibinfo  {journal} {Ecology Letters}\ }\textbf {\bibinfo {volume} {6}},\
  \bibinfo {pages} {673} (\bibinfo {year} {2003}{\natexlab{a}})}\BibitemShut
  {NoStop}%
\bibitem [{\citenamefont {Loreau}\ \emph
  {et~al.}(2003{\natexlab{b}})\citenamefont {Loreau}, \citenamefont {Mouquet},\
  and\ \citenamefont {Gonzalez}}]{loreau2003a}%
  \BibitemOpen
  \bibfield  {author} {\bibinfo {author} {\bibfnamefont {M.}~\bibnamefont
  {Loreau}}, \bibinfo {author} {\bibfnamefont {N.}~\bibnamefont {Mouquet}},\
  and\ \bibinfo {author} {\bibfnamefont {A.}~\bibnamefont {Gonzalez}},\
  }\bibfield  {title} {\bibinfo {title} {Biodiversity as spatial insurance in
  heterogeneous landscapes},\ }\href {https://doi.org/10.1073/pnas.2235465100}
  {\bibfield  {journal} {\bibinfo  {journal} {Proceedings of the National
  Academy of Sciences}\ }\textbf {\bibinfo {volume} {100}},\ \bibinfo {pages}
  {12765} (\bibinfo {year} {2003}{\natexlab{b}})}\BibitemShut {NoStop}%
\bibitem [{\citenamefont {Leibold}\ \emph {et~al.}(2004)\citenamefont
  {Leibold}, \citenamefont {Holyoak}, \citenamefont {Mouquet}, \citenamefont
  {Amarasekare}, \citenamefont {Chase}, \citenamefont {Hoopes}, \citenamefont
  {Holt}, \citenamefont {Shurin}, \citenamefont {Law}, \citenamefont {Tilman},
  \citenamefont {Loreau},\ and\ \citenamefont {Gonzalez}}]{leibold2004}%
  \BibitemOpen
  \bibfield  {author} {\bibinfo {author} {\bibfnamefont {M.~A.}\ \bibnamefont
  {Leibold}}, \bibinfo {author} {\bibfnamefont {M.}~\bibnamefont {Holyoak}},
  \bibinfo {author} {\bibfnamefont {N.}~\bibnamefont {Mouquet}}, \bibinfo
  {author} {\bibfnamefont {P.}~\bibnamefont {Amarasekare}}, \bibinfo {author}
  {\bibfnamefont {J.~M.}\ \bibnamefont {Chase}}, \bibinfo {author}
  {\bibfnamefont {M.~F.}\ \bibnamefont {Hoopes}}, \bibinfo {author}
  {\bibfnamefont {R.~D.}\ \bibnamefont {Holt}}, \bibinfo {author}
  {\bibfnamefont {J.~B.}\ \bibnamefont {Shurin}}, \bibinfo {author}
  {\bibfnamefont {R.}~\bibnamefont {Law}}, \bibinfo {author} {\bibfnamefont
  {D.}~\bibnamefont {Tilman}}, \bibinfo {author} {\bibfnamefont
  {M.}~\bibnamefont {Loreau}},\ and\ \bibinfo {author} {\bibfnamefont
  {A.}~\bibnamefont {Gonzalez}},\ }\bibfield  {title} {\bibinfo {title} {The
  metacommunity concept: A framework for multi-scale community ecology},\
  }\href {https://doi.org/10.1111/j.1461-0248.2004.00608.x} {\bibfield
  {journal} {\bibinfo  {journal} {Ecology Letters}\ }\textbf {\bibinfo {volume}
  {7}},\ \bibinfo {pages} {601} (\bibinfo {year} {2004})}\BibitemShut {NoStop}%
\bibitem [{\citenamefont {Gravel}\ \emph {et~al.}(2010)\citenamefont {Gravel},
  \citenamefont {Guichard}, \citenamefont {Loreau},\ and\ \citenamefont
  {Mouquet}}]{gravel2010}%
  \BibitemOpen
  \bibfield  {author} {\bibinfo {author} {\bibfnamefont {D.}~\bibnamefont
  {Gravel}}, \bibinfo {author} {\bibfnamefont {F.}~\bibnamefont {Guichard}},
  \bibinfo {author} {\bibfnamefont {M.}~\bibnamefont {Loreau}},\ and\ \bibinfo
  {author} {\bibfnamefont {N.}~\bibnamefont {Mouquet}},\ }\bibfield  {title}
  {\bibinfo {title} {Source and sink dynamics in meta-ecosystems},\ }\href
  {https://doi.org/10.1890/09-0843.1} {\bibfield  {journal} {\bibinfo
  {journal} {Ecology}\ }\textbf {\bibinfo {volume} {91}},\ \bibinfo {pages}
  {2172} (\bibinfo {year} {2010})}\BibitemShut {NoStop}%
\bibitem [{\citenamefont {Gravel}\ \emph {et~al.}(2016)\citenamefont {Gravel},
  \citenamefont {Massol},\ and\ \citenamefont {Leibold}}]{gravel2016}%
  \BibitemOpen
  \bibfield  {author} {\bibinfo {author} {\bibfnamefont {D.}~\bibnamefont
  {Gravel}}, \bibinfo {author} {\bibfnamefont {F.}~\bibnamefont {Massol}},\
  and\ \bibinfo {author} {\bibfnamefont {M.~A.}\ \bibnamefont {Leibold}},\
  }\bibfield  {title} {\bibinfo {title} {Stability and complexity in model
  meta-ecosystems},\ }\href {https://doi.org/10.1038/ncomms12457} {\bibfield
  {journal} {\bibinfo  {journal} {Nature Communications}\ }\textbf {\bibinfo
  {volume} {7}},\ \bibinfo {pages} {12457} (\bibinfo {year}
  {2016})}\BibitemShut {NoStop}%
\bibitem [{\citenamefont {Vikrant}\ \emph {et~al.}(2022)\citenamefont
  {Vikrant}, \citenamefont {Pettersson},\ and\ \citenamefont
  {Nilsson~Jacobi}}]{vikrant2022}%
  \BibitemOpen
  \bibfield  {author} {\bibinfo {author} {\bibfnamefont {A.}~\bibnamefont
  {Vikrant}}, \bibinfo {author} {\bibfnamefont {S.}~\bibnamefont
  {Pettersson}},\ and\ \bibinfo {author} {\bibfnamefont {M.}~\bibnamefont
  {Nilsson~Jacobi}},\ }\bibfield  {title} {\bibinfo {title} {Spatial coherence
  and the persistence of high diversity in spatially heterogeneous
  landscapes},\ }\href {https://doi.org/10.1002/ece3.9004} {\bibfield
  {journal} {\bibinfo  {journal} {Ecology and Evolution}\ }\textbf {\bibinfo
  {volume} {12}},\ \bibinfo {pages} {e9004} (\bibinfo {year}
  {2022})}\BibitemShut {NoStop}%
\bibitem [{\citenamefont {Garcia~Lorenzana}\ \emph {et~al.}(2024)\citenamefont
  {Garcia~Lorenzana}, \citenamefont {Altieri},\ and\ \citenamefont
  {Biroli}}]{garcialorenzana2024}%
  \BibitemOpen
  \bibfield  {author} {\bibinfo {author} {\bibfnamefont {G.}~\bibnamefont
  {Garcia~Lorenzana}}, \bibinfo {author} {\bibfnamefont {A.}~\bibnamefont
  {Altieri}},\ and\ \bibinfo {author} {\bibfnamefont {G.}~\bibnamefont
  {Biroli}},\ }\bibfield  {title} {\bibinfo {title} {Interactions and
  {{Migration Rescuing Ecological Diversity}}},\ }\href
  {https://doi.org/10.1103/PRXLife.2.013014} {\bibfield  {journal} {\bibinfo
  {journal} {PRX Life}\ }\textbf {\bibinfo {volume} {2}},\ \bibinfo {pages}
  {013014} (\bibinfo {year} {2024})}\BibitemShut {NoStop}%
\bibitem [{\citenamefont
  {Chesson}(2000{\natexlab{b}})}]{chesson_mechanisms_2000}%
  \BibitemOpen
  \bibfield  {author} {\bibinfo {author} {\bibfnamefont {P.}~\bibnamefont
  {Chesson}},\ }\bibfield  {title} {\bibinfo {title} {Mechanisms of
  {Maintenance} of {Species} {Diversity}},\ }\href
  {https://doi.org/10.1146/annurev.ecolsys.31.1.343} {\bibfield  {journal}
  {\bibinfo  {journal} {Annual Review of Ecology, Evolution, and Systematics}\
  }\textbf {\bibinfo {volume} {31}},\ \bibinfo {pages} {343} (\bibinfo {year}
  {2000}{\natexlab{b}})}\BibitemShut {NoStop}%
\bibitem [{\citenamefont {D'Odorico}\ \emph {et~al.}(2008)\citenamefont
  {D'Odorico}, \citenamefont {Laio}, \citenamefont {Ridolfi},\ and\
  \citenamefont {Lerdau}}]{dodorico_biodiversity_2008}%
  \BibitemOpen
  \bibfield  {author} {\bibinfo {author} {\bibfnamefont {P.}~\bibnamefont
  {D'Odorico}}, \bibinfo {author} {\bibfnamefont {F.}~\bibnamefont {Laio}},
  \bibinfo {author} {\bibfnamefont {L.}~\bibnamefont {Ridolfi}},\ and\ \bibinfo
  {author} {\bibfnamefont {M.~T.}\ \bibnamefont {Lerdau}},\ }\bibfield  {title}
  {\bibinfo {title} {Biodiversity enhancement induced by environmental noise},\
  }\href {https://doi.org/10.1016/j.jtbi.2008.09.007} {\bibfield  {journal}
  {\bibinfo  {journal} {Journal of Theoretical Biology}\ }\textbf {\bibinfo
  {volume} {255}},\ \bibinfo {pages} {332} (\bibinfo {year}
  {2008})}\BibitemShut {NoStop}%
\bibitem [{\citenamefont {Lai}\ and\ \citenamefont
  {Liu}(2005)}]{lai_noise_2005}%
  \BibitemOpen
  \bibfield  {author} {\bibinfo {author} {\bibfnamefont {Y.-C.}\ \bibnamefont
  {Lai}}\ and\ \bibinfo {author} {\bibfnamefont {Y.-R.}\ \bibnamefont {Liu}},\
  }\bibfield  {title} {\bibinfo {title} {Noise {Promotes} {Species} {Diversity}
  in {Nature}},\ }\href {https://doi.org/10.1103/PhysRevLett.94.038102}
  {\bibfield  {journal} {\bibinfo  {journal} {Physical Review Letters}\
  }\textbf {\bibinfo {volume} {94}},\ \bibinfo {pages} {038102} (\bibinfo
  {year} {2005})}\BibitemShut {NoStop}%
\bibitem [{\citenamefont {Jones}\ \emph {et~al.}(2024)\citenamefont {Jones},
  \citenamefont {Bundus}, \citenamefont {Shurin},\ and\ \citenamefont
  {Rifkin}}]{jones_dormancy_2024}%
  \BibitemOpen
  \bibfield  {author} {\bibinfo {author} {\bibfnamefont {N.~T.}\ \bibnamefont
  {Jones}}, \bibinfo {author} {\bibfnamefont {J.~D.}\ \bibnamefont {Bundus}},
  \bibinfo {author} {\bibfnamefont {J.~B.}\ \bibnamefont {Shurin}},\ and\
  \bibinfo {author} {\bibfnamefont {S.~A.}\ \bibnamefont {Rifkin}},\ }\bibfield
   {title} {\bibinfo {title} {Dormancy promotes coexistence in fluctuating
  environments},\ }\href {https://doi.org/10.1111/oik.10503} {\bibfield
  {journal} {\bibinfo  {journal} {Oikos}\ }\textbf {\bibinfo {volume} {2024}},\
  \bibinfo {pages} {e10503} (\bibinfo {year} {2024})}\BibitemShut {NoStop}%
\bibitem [{\citenamefont {Al-Hiyasat}\ \emph {et~al.}(2026)\citenamefont
  {Al-Hiyasat}, \citenamefont {Swartz}, \citenamefont {Gore},\ and\
  \citenamefont {Kardar}}]{AlHiyasat2026}%
  \BibitemOpen
  \bibfield  {author} {\bibinfo {author} {\bibfnamefont {A.}~\bibnamefont
  {Al-Hiyasat}}, \bibinfo {author} {\bibfnamefont {D.~W.}\ \bibnamefont
  {Swartz}}, \bibinfo {author} {\bibfnamefont {J.}~\bibnamefont {Gore}},\ and\
  \bibinfo {author} {\bibfnamefont {M.}~\bibnamefont {Kardar}},\ }\bibfield
  {title} {\bibinfo {title} {Spatiotemporal noise stabilizes unbounded
  diversity in strongly competitive communities},\ }\bibfield  {journal}
  {\bibinfo  {journal} {Proceedings of the National Academy of Sciences}\
  }\textbf {\bibinfo {volume} {123}},\ \href
  {https://doi.org/10.1073/pnas.2619598123} {10.1073/pnas.2619598123} (\bibinfo
  {year} {2026})\BibitemShut {NoStop}%
\bibitem [{\citenamefont {Levin}\ and\ \citenamefont
  {Segel}(1976)}]{levin_hypothesis_1976}%
  \BibitemOpen
  \bibfield  {author} {\bibinfo {author} {\bibfnamefont {S.~A.}\ \bibnamefont
  {Levin}}\ and\ \bibinfo {author} {\bibfnamefont {L.~A.}\ \bibnamefont
  {Segel}},\ }\bibfield  {title} {\bibinfo {title} {Hypothesis for origin of
  planktonic patchiness},\ }\href {https://doi.org/10.1038/259659a0} {\bibfield
   {journal} {\bibinfo  {journal} {Nature}\ }\textbf {\bibinfo {volume}
  {259}},\ \bibinfo {pages} {659} (\bibinfo {year} {1976})}\BibitemShut
  {NoStop}%
\bibitem [{\citenamefont {Bunin}(2017)}]{bunin2017}%
  \BibitemOpen
  \bibfield  {author} {\bibinfo {author} {\bibfnamefont {G.}~\bibnamefont
  {Bunin}},\ }\bibfield  {title} {\bibinfo {title} {Ecological communities with
  {{Lotka-Volterra}} dynamics},\ }\href
  {https://doi.org/10.1103/PhysRevE.95.042414} {\bibfield  {journal} {\bibinfo
  {journal} {Physical Review E}\ }\textbf {\bibinfo {volume} {95}},\ \bibinfo
  {pages} {1} (\bibinfo {year} {2017})}\BibitemShut {NoStop}%
\bibitem [{\citenamefont {Kessler}\ and\ \citenamefont
  {Shnerb}(2015)}]{kessler2015}%
  \BibitemOpen
  \bibfield  {author} {\bibinfo {author} {\bibfnamefont {D.~A.}\ \bibnamefont
  {Kessler}}\ and\ \bibinfo {author} {\bibfnamefont {N.~M.}\ \bibnamefont
  {Shnerb}},\ }\bibfield  {title} {\bibinfo {title} {Generalized model of
  island biodiversity},\ }\href {https://doi.org/10.1103/PhysRevE.91.042705}
  {\bibfield  {journal} {\bibinfo  {journal} {Physical Review E}\ }\textbf
  {\bibinfo {volume} {91}},\ \bibinfo {pages} {042705} (\bibinfo {year}
  {2015})},\ \Eprint {https://arxiv.org/abs/1408.3940} {arXiv:1408.3940}
  \BibitemShut {NoStop}%
\bibitem [{\citenamefont {Biroli}\ \emph {et~al.}(2018)\citenamefont {Biroli},
  \citenamefont {Bunin},\ and\ \citenamefont {Cammarota}}]{biroli2018a}%
  \BibitemOpen
  \bibfield  {author} {\bibinfo {author} {\bibfnamefont {G.}~\bibnamefont
  {Biroli}}, \bibinfo {author} {\bibfnamefont {G.}~\bibnamefont {Bunin}},\ and\
  \bibinfo {author} {\bibfnamefont {C.}~\bibnamefont {Cammarota}},\ }\bibfield
  {title} {\bibinfo {title} {Marginally stable equilibria in critical
  ecosystems},\ }\href {https://doi.org/10.1088/1367-2630/aada58} {\bibfield
  {journal} {\bibinfo  {journal} {New Journal of Physics}\ }\textbf {\bibinfo
  {volume} {20}},\ \bibinfo {pages} {083051} (\bibinfo {year}
  {2018})}\BibitemShut {NoStop}%
\bibitem [{\citenamefont {Arnoulx De~Pirey}\ and\ \citenamefont
  {Bunin}(2024)}]{arnoulxdepirey2024}%
  \BibitemOpen
  \bibfield  {author} {\bibinfo {author} {\bibfnamefont {T.}~\bibnamefont
  {Arnoulx De~Pirey}}\ and\ \bibinfo {author} {\bibfnamefont {G.}~\bibnamefont
  {Bunin}},\ }\bibfield  {title} {\bibinfo {title} {Many-{{Species Ecological
  Fluctuations}} as a {{Jump Process}} from the {{Brink}} of {{Extinction}}},\
  }\href {https://doi.org/10.1103/PhysRevX.14.011037} {\bibfield  {journal}
  {\bibinfo  {journal} {Physical Review X}\ }\textbf {\bibinfo {volume} {14}},\
  \bibinfo {pages} {011037} (\bibinfo {year} {2024})}\BibitemShut {NoStop}%
\bibitem [{\citenamefont {Arnoulx De~Pirey}\ and\ \citenamefont
  {Bunin}(2025)}]{arnoulxdepirey2025}%
  \BibitemOpen
  \bibfield  {author} {\bibinfo {author} {\bibfnamefont {T.}~\bibnamefont
  {Arnoulx De~Pirey}}\ and\ \bibinfo {author} {\bibfnamefont {G.}~\bibnamefont
  {Bunin}},\ }\bibfield  {title} {\bibinfo {title} {Critical behavior of a
  phase transition in the dynamics of interacting populations},\ }\href
  {https://doi.org/10.21468/SciPostPhys.18.2.051} {\bibfield  {journal}
  {\bibinfo  {journal} {SciPost Physics}\ }\textbf {\bibinfo {volume} {18}},\
  \bibinfo {pages} {051} (\bibinfo {year} {2025})}\BibitemShut {NoStop}%
\bibitem [{\citenamefont {Roy}\ \emph {et~al.}(2020)\citenamefont {Roy},
  \citenamefont {Barbier}, \citenamefont {Biroli},\ and\ \citenamefont
  {Bunin}}]{roy2020}%
  \BibitemOpen
  \bibfield  {author} {\bibinfo {author} {\bibfnamefont {F.}~\bibnamefont
  {Roy}}, \bibinfo {author} {\bibfnamefont {M.}~\bibnamefont {Barbier}},
  \bibinfo {author} {\bibfnamefont {G.}~\bibnamefont {Biroli}},\ and\ \bibinfo
  {author} {\bibfnamefont {G.}~\bibnamefont {Bunin}},\ }\bibfield  {title}
  {\bibinfo {title} {Complex interactions can create persistent fluctuations in
  high-diversity ecosystems},\ }\href
  {https://doi.org/10.1371/journal.pcbi.1007827} {\bibfield  {journal}
  {\bibinfo  {journal} {PLoS Computational Biology}\ }\textbf {\bibinfo
  {volume} {16}},\ \bibinfo {pages} {1} (\bibinfo {year} {2020})}\BibitemShut
  {NoStop}%
\bibitem [{\citenamefont {Pearce}\ \emph {et~al.}(2020)\citenamefont {Pearce},
  \citenamefont {Agarwala},\ and\ \citenamefont {Fisher}}]{pearce2020}%
  \BibitemOpen
  \bibfield  {author} {\bibinfo {author} {\bibfnamefont {M.~T.}\ \bibnamefont
  {Pearce}}, \bibinfo {author} {\bibfnamefont {A.}~\bibnamefont {Agarwala}},\
  and\ \bibinfo {author} {\bibfnamefont {D.~S.}\ \bibnamefont {Fisher}},\
  }\bibfield  {title} {\bibinfo {title} {Stabilization of extensive fine-scale
  diversity by ecologically driven spatiotemporal chaos},\ }\href
  {https://doi.org/10.1073/pnas.1915313117} {\bibfield  {journal} {\bibinfo
  {journal} {Proceedings of the National Academy of Sciences}\ }\textbf
  {\bibinfo {volume} {117}},\ \bibinfo {pages} {14572} (\bibinfo {year}
  {2020})}\BibitemShut {NoStop}%
\bibitem [{\citenamefont {Mahadevan}\ \emph {et~al.}(2023)\citenamefont
  {Mahadevan}, \citenamefont {Pearce},\ and\ \citenamefont
  {Fisher}}]{mahadevan2023}%
  \BibitemOpen
  \bibfield  {author} {\bibinfo {author} {\bibfnamefont {A.}~\bibnamefont
  {Mahadevan}}, \bibinfo {author} {\bibfnamefont {M.~T.}\ \bibnamefont
  {Pearce}},\ and\ \bibinfo {author} {\bibfnamefont {D.~S.}\ \bibnamefont
  {Fisher}},\ }\bibfield  {title} {\bibinfo {title} {Spatiotemporal ecological
  chaos enables gradual evolutionary diversification without niches or
  tradeoffs},\ }\href {https://doi.org/10.7554/eLife.82734} {\bibfield
  {journal} {\bibinfo  {journal} {eLife}\ }\textbf {\bibinfo {volume} {12}},\
  \bibinfo {pages} {e82734} (\bibinfo {year} {2023})}\BibitemShut {NoStop}%
\bibitem [{\citenamefont {Mittal}\ \emph {et~al.}(2003)\citenamefont {Mittal},
  \citenamefont {Budrene}, \citenamefont {Brenner},\ and\ \citenamefont {van
  Oudenaarden}}]{mittal_motility_2003}%
  \BibitemOpen
  \bibfield  {author} {\bibinfo {author} {\bibfnamefont {N.}~\bibnamefont
  {Mittal}}, \bibinfo {author} {\bibfnamefont {E.~O.}\ \bibnamefont {Budrene}},
  \bibinfo {author} {\bibfnamefont {M.~P.}\ \bibnamefont {Brenner}},\ and\
  \bibinfo {author} {\bibfnamefont {A.}~\bibnamefont {van Oudenaarden}},\
  }\bibfield  {title} {\bibinfo {title} {Motility of escherichia coli cells in
  clusters formed by chemotactic aggregation},\ }\href
  {https://doi.org/10.1073/pnas.2233626100} {\bibfield  {journal} {\bibinfo
  {journal} {Proceedings of the National Academy of Sciences}\ }\textbf
  {\bibinfo {volume} {100}},\ \bibinfo {pages} {13259} (\bibinfo {year}
  {2003})}\BibitemShut {NoStop}%
\bibitem [{\citenamefont {Raina}\ \emph {et~al.}(2022)\citenamefont {Raina},
  \citenamefont {Lambert}, \citenamefont {Parks}, \citenamefont {Rinke},
  \citenamefont {Siboni}, \citenamefont {Bramucci}, \citenamefont {Ostrowski},
  \citenamefont {Signal}, \citenamefont {Lutz}, \citenamefont {Mendis},
  \citenamefont {Rubino}, \citenamefont {Fernandez}, \citenamefont {Stocker},
  \citenamefont {Hugenholtz}, \citenamefont {Tyson},\ and\ \citenamefont
  {Seymour}}]{raina_chemotaxis_2022}%
  \BibitemOpen
  \bibfield  {author} {\bibinfo {author} {\bibfnamefont {J.-B.}\ \bibnamefont
  {Raina}}, \bibinfo {author} {\bibfnamefont {B.~S.}\ \bibnamefont {Lambert}},
  \bibinfo {author} {\bibfnamefont {D.~H.}\ \bibnamefont {Parks}}, \bibinfo
  {author} {\bibfnamefont {C.}~\bibnamefont {Rinke}}, \bibinfo {author}
  {\bibfnamefont {N.}~\bibnamefont {Siboni}}, \bibinfo {author} {\bibfnamefont
  {A.}~\bibnamefont {Bramucci}}, \bibinfo {author} {\bibfnamefont
  {M.}~\bibnamefont {Ostrowski}}, \bibinfo {author} {\bibfnamefont
  {B.}~\bibnamefont {Signal}}, \bibinfo {author} {\bibfnamefont
  {A.}~\bibnamefont {Lutz}}, \bibinfo {author} {\bibfnamefont {H.}~\bibnamefont
  {Mendis}}, \bibinfo {author} {\bibfnamefont {F.}~\bibnamefont {Rubino}},
  \bibinfo {author} {\bibfnamefont {V.~I.}\ \bibnamefont {Fernandez}}, \bibinfo
  {author} {\bibfnamefont {R.}~\bibnamefont {Stocker}}, \bibinfo {author}
  {\bibfnamefont {P.}~\bibnamefont {Hugenholtz}}, \bibinfo {author}
  {\bibfnamefont {G.~W.}\ \bibnamefont {Tyson}},\ and\ \bibinfo {author}
  {\bibfnamefont {J.~R.}\ \bibnamefont {Seymour}},\ }\bibfield  {title}
  {\bibinfo {title} {Chemotaxis shapes the microscale organization of the
  ocean’s microbiome},\ }\href {https://doi.org/10.1038/s41586-022-04614-3}
  {\bibfield  {journal} {\bibinfo  {journal} {Nature}\ }\textbf {\bibinfo
  {volume} {605}},\ \bibinfo {pages} {132} (\bibinfo {year}
  {2022})}\BibitemShut {NoStop}%
\bibitem [{\citenamefont {Shigesada}\ \emph {et~al.}(1979)\citenamefont
  {Shigesada}, \citenamefont {Kawasaki},\ and\ \citenamefont
  {Teramoto}}]{shigesada_spatial_1979}%
  \BibitemOpen
  \bibfield  {author} {\bibinfo {author} {\bibfnamefont {N.}~\bibnamefont
  {Shigesada}}, \bibinfo {author} {\bibfnamefont {K.}~\bibnamefont
  {Kawasaki}},\ and\ \bibinfo {author} {\bibfnamefont {E.}~\bibnamefont
  {Teramoto}},\ }\bibfield  {title} {\bibinfo {title} {Spatial segregation of
  interacting species},\ }\href {https://doi.org/10.1016/0022-5193(79)90258-3}
  {\bibfield  {journal} {\bibinfo  {journal} {Journal of Theoretical Biology}\
  }\textbf {\bibinfo {volume} {79}},\ \bibinfo {pages} {83} (\bibinfo {year}
  {1979})}\BibitemShut {NoStop}%
\bibitem [{\citenamefont {Kareiva}\ and\ \citenamefont
  {Odell}(1987)}]{kareiva_swarms_1987}%
  \BibitemOpen
  \bibfield  {author} {\bibinfo {author} {\bibfnamefont {P.}~\bibnamefont
  {Kareiva}}\ and\ \bibinfo {author} {\bibfnamefont {G.}~\bibnamefont
  {Odell}},\ }\bibfield  {title} {\bibinfo {title} {Swarms of {Predators}
  {Exhibit} "{Preytaxis}" if {Individual} {Predators} {Use} {Area}-{Restricted}
  {Search}},\ }\href {https://doi.org/10.1086/284707} {\bibfield  {journal}
  {\bibinfo  {journal} {The American Naturalist}\ }\textbf {\bibinfo {volume}
  {130}},\ \bibinfo {pages} {233} (\bibinfo {year} {1987})}\BibitemShut
  {NoStop}%
\bibitem [{\citenamefont {Ainseba}\ \emph {et~al.}(2008)\citenamefont
  {Ainseba}, \citenamefont {Bendahmane},\ and\ \citenamefont
  {Noussair}}]{ainseba_reactiondiffusion_2008}%
  \BibitemOpen
  \bibfield  {author} {\bibinfo {author} {\bibfnamefont {B.}~\bibnamefont
  {Ainseba}}, \bibinfo {author} {\bibfnamefont {M.}~\bibnamefont
  {Bendahmane}},\ and\ \bibinfo {author} {\bibfnamefont {A.}~\bibnamefont
  {Noussair}},\ }\bibfield  {title} {\bibinfo {title} {A reaction–diffusion
  system modeling predator–prey with prey-taxis},\ }\href
  {https://doi.org/10.1016/j.nonrwa.2007.06.017} {\bibfield  {journal}
  {\bibinfo  {journal} {Nonlinear Analysis: Real World Applications}\ }\textbf
  {\bibinfo {volume} {9}},\ \bibinfo {pages} {2086} (\bibinfo {year}
  {2008})}\BibitemShut {NoStop}%
\bibitem [{\citenamefont {Lee}\ \emph {et~al.}(2009)\citenamefont {Lee},
  \citenamefont {Hillen},\ and\ \citenamefont {Lewis}}]{lee_pattern_2009}%
  \BibitemOpen
  \bibfield  {author} {\bibinfo {author} {\bibfnamefont {J.~M.}\ \bibnamefont
  {Lee}}, \bibinfo {author} {\bibfnamefont {T.}~\bibnamefont {Hillen}},\ and\
  \bibinfo {author} {\bibfnamefont {M.~A.}\ \bibnamefont {Lewis}},\ }\bibfield
  {title} {\bibinfo {title} {Pattern formation in prey-taxis systems},\ }\href
  {https://doi.org/10.1080/17513750802716112} {\bibfield  {journal} {\bibinfo
  {journal} {Journal of Biological Dynamics}\ }\textbf {\bibinfo {volume}
  {3}},\ \bibinfo {pages} {551} (\bibinfo {year} {2009})}\BibitemShut {NoStop}%
\bibitem [{\citenamefont {Fuest}(2020)}]{fuest_global_2020}%
  \BibitemOpen
  \bibfield  {author} {\bibinfo {author} {\bibfnamefont {M.}~\bibnamefont
  {Fuest}},\ }\bibfield  {title} {\bibinfo {title} {Global {Solutions} near
  {Homogeneous} {Steady} {States} in a {Multidimensional} {Population} {Model}
  with {Both} {Predator}- and {Prey}-{Taxis}},\ }\href
  {https://doi.org/10.1137/20M1344536} {\bibfield  {journal} {\bibinfo
  {journal} {SIAM Journal on Mathematical Analysis}\ }\textbf {\bibinfo
  {volume} {52}},\ \bibinfo {pages} {5865} (\bibinfo {year}
  {2020})}\BibitemShut {NoStop}%
\bibitem [{\citenamefont {Mao}\ \emph {et~al.}(2019)\citenamefont {Mao},
  \citenamefont {Kuldinow}, \citenamefont {Haataja},\ and\ \citenamefont
  {Košmrlj}}]{Mao2019}%
  \BibitemOpen
  \bibfield  {author} {\bibinfo {author} {\bibfnamefont {S.}~\bibnamefont
  {Mao}}, \bibinfo {author} {\bibfnamefont {D.}~\bibnamefont {Kuldinow}},
  \bibinfo {author} {\bibfnamefont {M.~P.}\ \bibnamefont {Haataja}},\ and\
  \bibinfo {author} {\bibfnamefont {A.}~\bibnamefont {Košmrlj}},\ }\bibfield
  {title} {\bibinfo {title} {Phase behavior and morphology of multicomponent
  liquid mixtures},\ }\href {https://doi.org/10.1039/c8sm02045k} {\bibfield
  {journal} {\bibinfo  {journal} {Soft Matter}\ }\textbf {\bibinfo {volume}
  {15}},\ \bibinfo {pages} {1297} (\bibinfo {year} {2019})}\BibitemShut
  {NoStop}%
\bibitem [{\citenamefont {Shrinivas}\ and\ \citenamefont
  {Brenner}(2021)}]{shrinivas2021}%
  \BibitemOpen
  \bibfield  {author} {\bibinfo {author} {\bibfnamefont {K.}~\bibnamefont
  {Shrinivas}}\ and\ \bibinfo {author} {\bibfnamefont {M.~P.}\ \bibnamefont
  {Brenner}},\ }\bibfield  {title} {\bibinfo {title} {Phase separation in
  fluids with many interacting components},\ }\href
  {https://doi.org/10.1073/pnas.2108551118} {\bibfield  {journal} {\bibinfo
  {journal} {Proceedings of the National Academy of Sciences}\ }\textbf
  {\bibinfo {volume} {118}},\ \bibinfo {pages} {e2108551118} (\bibinfo {year}
  {2021})}\BibitemShut {NoStop}%
\bibitem [{\citenamefont {Parkavousi}\ \emph {et~al.}(2025)\citenamefont
  {Parkavousi}, \citenamefont {Rana}, \citenamefont {Golestanian},\ and\
  \citenamefont {Saha}}]{Parkavousi2025}%
  \BibitemOpen
  \bibfield  {author} {\bibinfo {author} {\bibfnamefont {L.}~\bibnamefont
  {Parkavousi}}, \bibinfo {author} {\bibfnamefont {N.}~\bibnamefont {Rana}},
  \bibinfo {author} {\bibfnamefont {R.}~\bibnamefont {Golestanian}},\ and\
  \bibinfo {author} {\bibfnamefont {S.}~\bibnamefont {Saha}},\ }\bibfield
  {title} {\bibinfo {title} {Enhanced stability and chaotic condensates in
  multispecies nonreciprocal mixtures},\ }\href
  {https://doi.org/10.1103/physrevlett.134.148301} {\bibfield  {journal}
  {\bibinfo  {journal} {Physical Review Letters}\ }\textbf {\bibinfo {volume}
  {134}},\ \bibinfo {pages} {148301} (\bibinfo {year} {2025})}\BibitemShut
  {NoStop}%
\bibitem [{\citenamefont {Braz~Teixeira}\ \emph {et~al.}(2024)\citenamefont
  {Braz~Teixeira}, \citenamefont {Carugno}, \citenamefont {Neri},\ and\
  \citenamefont {Sartori}}]{braz_teixeira_liquid_2024}%
  \BibitemOpen
  \bibfield  {author} {\bibinfo {author} {\bibfnamefont {R.}~\bibnamefont
  {Braz~Teixeira}}, \bibinfo {author} {\bibfnamefont {G.}~\bibnamefont
  {Carugno}}, \bibinfo {author} {\bibfnamefont {I.}~\bibnamefont {Neri}},\ and\
  \bibinfo {author} {\bibfnamefont {P.}~\bibnamefont {Sartori}},\ }\bibfield
  {title} {\bibinfo {title} {Liquid {Hopfield} model: {Retrieval} and
  localization in multicomponent liquid mixtures},\ }\href
  {https://doi.org/10.1073/pnas.2320504121} {\bibfield  {journal} {\bibinfo
  {journal} {Proceedings of the National Academy of Sciences}\ }\textbf
  {\bibinfo {volume} {121}},\ \bibinfo {pages} {e2320504121} (\bibinfo {year}
  {2024})}\BibitemShut {NoStop}%
\bibitem [{\citenamefont {Jacobs}\ and\ \citenamefont
  {Frenkel}(2017)}]{jacobs_phase_2017}%
  \BibitemOpen
  \bibfield  {author} {\bibinfo {author} {\bibfnamefont {W.~M.}\ \bibnamefont
  {Jacobs}}\ and\ \bibinfo {author} {\bibfnamefont {D.}~\bibnamefont
  {Frenkel}},\ }\bibfield  {title} {\bibinfo {title} {Phase {Transitions} in
  {Biological} {Systems} with {Many} {Components}},\ }\href
  {https://doi.org/10.1016/j.bpj.2016.10.043} {\bibfield  {journal} {\bibinfo
  {journal} {Biophysical Journal}\ }\textbf {\bibinfo {volume} {112}},\
  \bibinfo {pages} {683} (\bibinfo {year} {2017})}\BibitemShut {NoStop}%
\bibitem [{\citenamefont {Sear}\ and\ \citenamefont
  {Cuesta}(2003)}]{sear_instabilities_2003}%
  \BibitemOpen
  \bibfield  {author} {\bibinfo {author} {\bibfnamefont {R.~P.}\ \bibnamefont
  {Sear}}\ and\ \bibinfo {author} {\bibfnamefont {J.~A.}\ \bibnamefont
  {Cuesta}},\ }\bibfield  {title} {\bibinfo {title} {Instabilities in {Complex}
  {Mixtures} with a {Large} {Number} of {Components}},\ }\href
  {https://doi.org/10.1103/PhysRevLett.91.245701} {\bibfield  {journal}
  {\bibinfo  {journal} {Physical Review Letters}\ }\textbf {\bibinfo {volume}
  {91}},\ \bibinfo {pages} {245701} (\bibinfo {year} {2003})}\BibitemShut
  {NoStop}%
\bibitem [{\citenamefont {Agudo-Canalejo}\ and\ \citenamefont
  {Golestanian}(2019)}]{agudo-canalejo_active_2019}%
  \BibitemOpen
  \bibfield  {author} {\bibinfo {author} {\bibfnamefont {J.}~\bibnamefont
  {Agudo-Canalejo}}\ and\ \bibinfo {author} {\bibfnamefont {R.}~\bibnamefont
  {Golestanian}},\ }\bibfield  {title} {\bibinfo {title} {Active {Phase}
  {Separation} in {Mixtures} of {Chemically} {Interacting} {Particles}},\
  }\href {https://doi.org/10.1103/PhysRevLett.123.018101} {\bibfield  {journal}
  {\bibinfo  {journal} {Physical Review Letters}\ }\textbf {\bibinfo {volume}
  {123}},\ \bibinfo {pages} {018101} (\bibinfo {year} {2019})}\BibitemShut
  {NoStop}%
\bibitem [{\citenamefont {Keller}\ and\ \citenamefont
  {Segel}(1970)}]{keller_initiation_1970}%
  \BibitemOpen
  \bibfield  {author} {\bibinfo {author} {\bibfnamefont {E.~F.}\ \bibnamefont
  {Keller}}\ and\ \bibinfo {author} {\bibfnamefont {L.~A.}\ \bibnamefont
  {Segel}},\ }\bibfield  {title} {\bibinfo {title} {Initiation of slime mold
  aggregation viewed as an instability},\ }\href
  {https://doi.org/10.1016/0022-5193(70)90092-5} {\bibfield  {journal}
  {\bibinfo  {journal} {Journal of Theoretical Biology}\ }\textbf {\bibinfo
  {volume} {26}},\ \bibinfo {pages} {399} (\bibinfo {year} {1970})}\BibitemShut
  {NoStop}%
\bibitem [{\citenamefont {Potts}\ and\ \citenamefont
  {Lewis}(2019)}]{Potts2019}%
  \BibitemOpen
  \bibfield  {author} {\bibinfo {author} {\bibfnamefont {J.~R.}\ \bibnamefont
  {Potts}}\ and\ \bibinfo {author} {\bibfnamefont {M.~A.}\ \bibnamefont
  {Lewis}},\ }\bibfield  {title} {\bibinfo {title} {Spatial memory and
  taxis-driven pattern formation in model ecosystems},\ }\href
  {https://doi.org/10.1007/s11538-019-00626-9} {\bibfield  {journal} {\bibinfo
  {journal} {Bulletin of Mathematical Biology}\ }\textbf {\bibinfo {volume}
  {81}},\ \bibinfo {pages} {2725} (\bibinfo {year} {2019})}\BibitemShut
  {NoStop}%
\bibitem [{\citenamefont {Curatolo}\ \emph {et~al.}(2020)\citenamefont
  {Curatolo}, \citenamefont {Zhou}, \citenamefont {Zhao}, \citenamefont {Liu},
  \citenamefont {Daerr}, \citenamefont {Tailleur},\ and\ \citenamefont
  {Huang}}]{curatolo_cooperative_2020}%
  \BibitemOpen
  \bibfield  {author} {\bibinfo {author} {\bibfnamefont {A.~I.}\ \bibnamefont
  {Curatolo}}, \bibinfo {author} {\bibfnamefont {N.}~\bibnamefont {Zhou}},
  \bibinfo {author} {\bibfnamefont {Y.}~\bibnamefont {Zhao}}, \bibinfo {author}
  {\bibfnamefont {C.}~\bibnamefont {Liu}}, \bibinfo {author} {\bibfnamefont
  {A.}~\bibnamefont {Daerr}}, \bibinfo {author} {\bibfnamefont
  {J.}~\bibnamefont {Tailleur}},\ and\ \bibinfo {author} {\bibfnamefont
  {J.}~\bibnamefont {Huang}},\ }\bibfield  {title} {\bibinfo {title}
  {Cooperative pattern formation in multi-component bacterial systems through
  reciprocal motility regulation},\ }\href
  {https://doi.org/10.1038/s41567-020-0964-z} {\bibfield  {journal} {\bibinfo
  {journal} {Nature Physics}\ }\textbf {\bibinfo {volume} {16}},\ \bibinfo
  {pages} {1152} (\bibinfo {year} {2020})}\BibitemShut {NoStop}%
\bibitem [{\citenamefont {Dinelli}\ \emph {et~al.}(2026)\citenamefont
  {Dinelli}, \citenamefont {Altieri},\ and\ \citenamefont
  {Tailleur}}]{dinelli_random_2026}%
  \BibitemOpen
  \bibfield  {author} {\bibinfo {author} {\bibfnamefont {A.}~\bibnamefont
  {Dinelli}}, \bibinfo {author} {\bibfnamefont {A.}~\bibnamefont {Altieri}},\
  and\ \bibinfo {author} {\bibfnamefont {J.}~\bibnamefont {Tailleur}},\
  }\bibfield  {title} {\bibinfo {title} {Random motility regulation as a
  generic mechanism of community formation},\ }\href
  {https://doi.org/10.1103/cl1f-mfgp} {\bibfield  {journal} {\bibinfo
  {journal} {Physical Review E}\ }\textbf {\bibinfo {volume} {114}},\ \bibinfo
  {pages} {014404} (\bibinfo {year} {2026})}\BibitemShut {NoStop}%
\bibitem [{\citenamefont {Zakine}\ \emph {et~al.}(2024)\citenamefont {Zakine},
  \citenamefont {{Garnier-Brun}}, \citenamefont {Becharat},\ and\ \citenamefont
  {Benzaquen}}]{zakine2024}%
  \BibitemOpen
  \bibfield  {author} {\bibinfo {author} {\bibfnamefont {R.}~\bibnamefont
  {Zakine}}, \bibinfo {author} {\bibfnamefont {J.}~\bibnamefont
  {{Garnier-Brun}}}, \bibinfo {author} {\bibfnamefont {A.-C.}\ \bibnamefont
  {Becharat}},\ and\ \bibinfo {author} {\bibfnamefont {M.}~\bibnamefont
  {Benzaquen}},\ }\bibfield  {title} {\bibinfo {title} {Socioeconomic agents as
  active matter in nonequilibrium {{Sakoda-Schelling}} models},\ }\href
  {https://doi.org/10.1103/PhysRevE.109.044310} {\bibfield  {journal} {\bibinfo
   {journal} {Physical Review E}\ }\textbf {\bibinfo {volume} {109}},\ \bibinfo
  {pages} {044310} (\bibinfo {year} {2024})}\BibitemShut {NoStop}%
\bibitem [{\citenamefont {Seara}\ \emph {et~al.}(2025)\citenamefont {Seara},
  \citenamefont {Colen}, \citenamefont {Fruchart}, \citenamefont {Avni},
  \citenamefont {Martin},\ and\ \citenamefont {Vitelli}}]{seara2025}%
  \BibitemOpen
  \bibfield  {author} {\bibinfo {author} {\bibfnamefont {D.~S.}\ \bibnamefont
  {Seara}}, \bibinfo {author} {\bibfnamefont {J.}~\bibnamefont {Colen}},
  \bibinfo {author} {\bibfnamefont {M.}~\bibnamefont {Fruchart}}, \bibinfo
  {author} {\bibfnamefont {Y.}~\bibnamefont {Avni}}, \bibinfo {author}
  {\bibfnamefont {D.~G.}\ \bibnamefont {Martin}},\ and\ \bibinfo {author}
  {\bibfnamefont {V.}~\bibnamefont {Vitelli}},\ }\bibfield  {title} {\bibinfo
  {title} {Sociohydrodynamics: {{Data-driven}} modeling of social behavior},\
  }\href {https://doi.org/10.1073/pnas.2508692122} {\bibfield  {journal}
  {\bibinfo  {journal} {Proceedings of the National Academy of Sciences}\
  }\textbf {\bibinfo {volume} {122}},\ \bibinfo {pages} {e2508692122} (\bibinfo
  {year} {2025})}\BibitemShut {NoStop}%
\bibitem [{\citenamefont {{Garnier-Brun}}\ \emph {et~al.}(2025)\citenamefont
  {{Garnier-Brun}}, \citenamefont {Zakine},\ and\ \citenamefont
  {Benzaquen}}]{garnier-brun2025}%
  \BibitemOpen
  \bibfield  {author} {\bibinfo {author} {\bibfnamefont {J.}~\bibnamefont
  {{Garnier-Brun}}}, \bibinfo {author} {\bibfnamefont {R.}~\bibnamefont
  {Zakine}},\ and\ \bibinfo {author} {\bibfnamefont {M.}~\bibnamefont
  {Benzaquen}},\ }\bibfield  {title} {\bibinfo {title} {Hydrodynamics of
  {{Cooperation}} and {{Self-Interest}} in a {{Two-Population Occupation
  Model}}},\ }\href {https://doi.org/10.1103/3bj7-jc92} {\bibfield  {journal}
  {\bibinfo  {journal} {Physical Review Letters}\ }\textbf {\bibinfo {volume}
  {135}},\ \bibinfo {pages} {107402} (\bibinfo {year} {2025})}\BibitemShut
  {NoStop}%
\bibitem [{\citenamefont {Sahoo}\ \emph {et~al.}(2025)\citenamefont {Sahoo},
  \citenamefont {Mandal},\ and\ \citenamefont {Sollich}}]{sahoo2025}%
  \BibitemOpen
  \bibfield  {author} {\bibinfo {author} {\bibfnamefont {B.}~\bibnamefont
  {Sahoo}}, \bibinfo {author} {\bibfnamefont {R.}~\bibnamefont {Mandal}},\ and\
  \bibinfo {author} {\bibfnamefont {P.}~\bibnamefont {Sollich}},\ }\href
  {https://doi.org/10.48550/arXiv.2508.02814} {\bibinfo {title} {Nonreciprocal
  {{Model B}}: {{The}} role of mobilities and nonreciprocal interfacial
  forces}} (\bibinfo {year} {2025}),\ \bibinfo {note} {comment: 11 pages, 7
  figures},\ \Eprint {https://arxiv.org/abs/2508.02814} {arXiv:2508.02814
  [cond-mat]} \BibitemShut {NoStop}%
\bibitem [{\citenamefont {{Frohoff-H{\"u}lsmann}}\ \emph
  {et~al.}(2021)\citenamefont {{Frohoff-H{\"u}lsmann}}, \citenamefont
  {Wrembel},\ and\ \citenamefont {Thiele}}]{frohoff-hulsmann2021}%
  \BibitemOpen
  \bibfield  {author} {\bibinfo {author} {\bibfnamefont {T.}~\bibnamefont
  {{Frohoff-H{\"u}lsmann}}}, \bibinfo {author} {\bibfnamefont {J.}~\bibnamefont
  {Wrembel}},\ and\ \bibinfo {author} {\bibfnamefont {U.}~\bibnamefont
  {Thiele}},\ }\bibfield  {title} {\bibinfo {title} {Suppression of coarsening
  and emergence of oscillatory behavior in a {{Cahn-Hilliard}} model with
  nonvariational coupling},\ }\href
  {https://doi.org/10.1103/PhysRevE.103.042602} {\bibfield  {journal} {\bibinfo
   {journal} {Physical Review E}\ }\textbf {\bibinfo {volume} {103}},\ \bibinfo
  {pages} {042602} (\bibinfo {year} {2021})}\BibitemShut {NoStop}%
\bibitem [{\citenamefont {Frohoff-Hülsmann}\ and\ \citenamefont
  {Thiele}(2023)}]{FrohoffHuelsmann2023}%
  \BibitemOpen
  \bibfield  {author} {\bibinfo {author} {\bibfnamefont {T.}~\bibnamefont
  {Frohoff-Hülsmann}}\ and\ \bibinfo {author} {\bibfnamefont {U.}~\bibnamefont
  {Thiele}},\ }\bibfield  {title} {\bibinfo {title} {Nonreciprocal
  cahn-hilliard model emerges as a universal amplitude equation},\ }\href
  {https://doi.org/10.1103/physrevlett.131.107201} {\bibfield  {journal}
  {\bibinfo  {journal} {Physical Review Letters}\ }\textbf {\bibinfo {volume}
  {131}},\ \bibinfo {pages} {107201} (\bibinfo {year} {2023})}\BibitemShut
  {NoStop}%
\bibitem [{\citenamefont {You}\ \emph {et~al.}(2020)\citenamefont {You},
  \citenamefont {Baskaran},\ and\ \citenamefont {Marchetti}}]{you2020}%
  \BibitemOpen
  \bibfield  {author} {\bibinfo {author} {\bibfnamefont {Z.}~\bibnamefont
  {You}}, \bibinfo {author} {\bibfnamefont {A.}~\bibnamefont {Baskaran}},\ and\
  \bibinfo {author} {\bibfnamefont {M.~C.}\ \bibnamefont {Marchetti}},\
  }\bibfield  {title} {\bibinfo {title} {Nonreciprocity as a generic route to
  traveling states},\ }\href {https://doi.org/10.1073/pnas.2010318117}
  {\bibfield  {journal} {\bibinfo  {journal} {Proceedings of the National
  Academy of Sciences}\ }\textbf {\bibinfo {volume} {117}},\ \bibinfo {pages}
  {19767} (\bibinfo {year} {2020})}\BibitemShut {NoStop}%
\bibitem [{\citenamefont {Saha}\ \emph {et~al.}(2020)\citenamefont {Saha},
  \citenamefont {{Agudo-Canalejo}},\ and\ \citenamefont
  {Golestanian}}]{saha2020}%
  \BibitemOpen
  \bibfield  {author} {\bibinfo {author} {\bibfnamefont {S.}~\bibnamefont
  {Saha}}, \bibinfo {author} {\bibfnamefont {J.}~\bibnamefont
  {{Agudo-Canalejo}}},\ and\ \bibinfo {author} {\bibfnamefont {R.}~\bibnamefont
  {Golestanian}},\ }\bibfield  {title} {\bibinfo {title} {Scalar {{Active
  Mixtures}}: {{The Nonreciprocal Cahn-Hilliard Model}}},\ }\href
  {https://doi.org/10.1103/PhysRevX.10.041009} {\bibfield  {journal} {\bibinfo
  {journal} {Physical Review X}\ }\textbf {\bibinfo {volume} {10}},\ \bibinfo
  {pages} {041009} (\bibinfo {year} {2020})}\BibitemShut {NoStop}%
\bibitem [{\citenamefont {Brauns}\ and\ \citenamefont
  {Marchetti}(2024)}]{Brauns2024}%
  \BibitemOpen
  \bibfield  {author} {\bibinfo {author} {\bibfnamefont {F.}~\bibnamefont
  {Brauns}}\ and\ \bibinfo {author} {\bibfnamefont {M.~C.}\ \bibnamefont
  {Marchetti}},\ }\bibfield  {title} {\bibinfo {title} {Nonreciprocal pattern
  formation of conserved fields},\ }\href
  {https://doi.org/10.1103/physrevx.14.021014} {\bibfield  {journal} {\bibinfo
  {journal} {Physical Review X}\ }\textbf {\bibinfo {volume} {14}},\ \bibinfo
  {pages} {021014} (\bibinfo {year} {2024})}\BibitemShut {NoStop}%
\bibitem [{\citenamefont {Greve}\ \emph {et~al.}(2025)\citenamefont {Greve},
  \citenamefont {Lovato}, \citenamefont {Frohoff-Hülsmann},\ and\
  \citenamefont {Thiele}}]{Greve2025}%
  \BibitemOpen
  \bibfield  {author} {\bibinfo {author} {\bibfnamefont {D.}~\bibnamefont
  {Greve}}, \bibinfo {author} {\bibfnamefont {G.}~\bibnamefont {Lovato}},
  \bibinfo {author} {\bibfnamefont {T.}~\bibnamefont {Frohoff-Hülsmann}},\
  and\ \bibinfo {author} {\bibfnamefont {U.}~\bibnamefont {Thiele}},\
  }\bibfield  {title} {\bibinfo {title} {Coexistence of uniform and oscillatory
  states resulting from nonreciprocity and conservation laws},\ }\href
  {https://doi.org/10.1103/physrevlett.134.018303} {\bibfield  {journal}
  {\bibinfo  {journal} {Physical Review Letters}\ }\textbf {\bibinfo {volume}
  {134}},\ \bibinfo {pages} {018303} (\bibinfo {year} {2025})}\BibitemShut
  {NoStop}%
\bibitem [{\citenamefont {Tsyganov}\ \emph {et~al.}(2003)\citenamefont
  {Tsyganov}, \citenamefont {Brindley}, \citenamefont {Holden},\ and\
  \citenamefont {Biktashev}}]{tsyganov2003}%
  \BibitemOpen
  \bibfield  {author} {\bibinfo {author} {\bibfnamefont {M.~A.}\ \bibnamefont
  {Tsyganov}}, \bibinfo {author} {\bibfnamefont {J.}~\bibnamefont {Brindley}},
  \bibinfo {author} {\bibfnamefont {A.~V.}\ \bibnamefont {Holden}},\ and\
  \bibinfo {author} {\bibfnamefont {V.~N.}\ \bibnamefont {Biktashev}},\
  }\bibfield  {title} {\bibinfo {title} {Quasisoliton {{Interaction}} of
  {{Pursuit-Evasion Waves}} in a {{Predator-Prey System}}},\ }\href
  {https://doi.org/10.1103/PhysRevLett.91.218102} {\bibfield  {journal}
  {\bibinfo  {journal} {Physical Review Letters}\ }\textbf {\bibinfo {volume}
  {91}},\ \bibinfo {pages} {218102} (\bibinfo {year} {2003})}\BibitemShut
  {NoStop}%
\bibitem [{\citenamefont {Narla}\ \emph {et~al.}(2021)\citenamefont {Narla},
  \citenamefont {Cremer},\ and\ \citenamefont {Hwa}}]{Narla2021}%
  \BibitemOpen
  \bibfield  {author} {\bibinfo {author} {\bibfnamefont {A.~V.}\ \bibnamefont
  {Narla}}, \bibinfo {author} {\bibfnamefont {J.}~\bibnamefont {Cremer}},\ and\
  \bibinfo {author} {\bibfnamefont {T.}~\bibnamefont {Hwa}},\ }\bibfield
  {title} {\bibinfo {title} {A traveling-wave solution for bacterial chemotaxis
  with growth},\ }\bibfield  {journal} {\bibinfo  {journal} {Proceedings of the
  National Academy of Sciences}\ }\textbf {\bibinfo {volume} {118}},\ \href
  {https://doi.org/10.1073/pnas.2105138118} {10.1073/pnas.2105138118} (\bibinfo
  {year} {2021})\BibitemShut {NoStop}%
\bibitem [{\citenamefont {Clerc}\ \emph {et~al.}(2025)\citenamefont {Clerc},
  \citenamefont {Schreier}, \citenamefont {Słomka}, \citenamefont {Smith},
  \citenamefont {Fu}, \citenamefont {Seymour}, \citenamefont {Raina},
  \citenamefont {Moran},\ and\ \citenamefont
  {Stocker}}]{clerc_chemotaxis_2025}%
  \BibitemOpen
  \bibfield  {author} {\bibinfo {author} {\bibfnamefont {E.~E.}\ \bibnamefont
  {Clerc}}, \bibinfo {author} {\bibfnamefont {J.~E.}\ \bibnamefont {Schreier}},
  \bibinfo {author} {\bibfnamefont {J.}~\bibnamefont {Słomka}}, \bibinfo
  {author} {\bibfnamefont {C.~B.}\ \bibnamefont {Smith}}, \bibinfo {author}
  {\bibfnamefont {H.}~\bibnamefont {Fu}}, \bibinfo {author} {\bibfnamefont
  {J.~R.}\ \bibnamefont {Seymour}}, \bibinfo {author} {\bibfnamefont {J.-B.}\
  \bibnamefont {Raina}}, \bibinfo {author} {\bibfnamefont {M.~A.}\ \bibnamefont
  {Moran}},\ and\ \bibinfo {author} {\bibfnamefont {R.}~\bibnamefont
  {Stocker}},\ }\bibfield  {title} {\bibinfo {title} {Chemotaxis, growth, and
  inter-species interactions shape early bacterial community assembly},\ }\href
  {https://doi.org/10.1093/ismejo/wraf101} {\bibfield  {journal} {\bibinfo
  {journal} {The ISME Journal}\ }\textbf {\bibinfo {volume} {19}},\ \bibinfo
  {pages} {wraf101} (\bibinfo {year} {2025})}\BibitemShut {NoStop}%
\bibitem [{Note1()}]{Note1}%
  \BibitemOpen
  \bibinfo {note} {This form for $\protect \mathbf {v}_i$ is obtained by
  assuming that each species $i$ assigns a \enquote {utility} to every density
  composition, $\pi _i(\lbrace \rho _j \rbrace )$, and moves up gradients of
  that utility function (see EM). If the utility functions do not obey the
  relation $\partial \pi _i / \partial \rho _j = \partial \pi _j / \partial
  \rho _i$ for all $i$ and $j$, the utility functions are said to be
  incompatible and lead to non-reciprocal taxis interactions~\cite
  {seara2025}.}\BibitemShut {Stop}%
\bibitem [{\citenamefont {Schmitz}(2017)}]{schmitz_predator_2017}%
  \BibitemOpen
  \bibfield  {author} {\bibinfo {author} {\bibfnamefont {O.}~\bibnamefont
  {Schmitz}},\ }\bibfield  {title} {\bibinfo {title} {Predator and prey
  functional traits: understanding the adaptive machinery driving
  predator–prey interactions},\ }\href
  {https://doi.org/10.12688/f1000research.11813.1} {\bibfield  {journal}
  {\bibinfo  {journal} {F1000Research}\ }\textbf {\bibinfo {volume} {6}},\
  \bibinfo {pages} {1767} (\bibinfo {year} {2017})}\BibitemShut {NoStop}%
\bibitem [{\citenamefont {Crisanti}\ and\ \citenamefont
  {Sompolinsky}(1987)}]{crisanti1987}%
  \BibitemOpen
  \bibfield  {author} {\bibinfo {author} {\bibfnamefont {A.}~\bibnamefont
  {Crisanti}}\ and\ \bibinfo {author} {\bibfnamefont {H.}~\bibnamefont
  {Sompolinsky}},\ }\bibfield  {title} {\bibinfo {title} {Dynamics of spin
  systems with randomly asymmetric bonds: {{Langevin}} dynamics and a spherical
  model},\ }\href {https://doi.org/10.1103/PhysRevA.36.4922} {\bibfield
  {journal} {\bibinfo  {journal} {Physical Review A}\ }\textbf {\bibinfo
  {volume} {36}},\ \bibinfo {pages} {4922} (\bibinfo {year}
  {1987})}\BibitemShut {NoStop}%
\bibitem [{\citenamefont {Sompolinsky}\ and\ \citenamefont
  {Zippelius}(1982)}]{sompolinsky1982}%
  \BibitemOpen
  \bibfield  {author} {\bibinfo {author} {\bibfnamefont {H.}~\bibnamefont
  {Sompolinsky}}\ and\ \bibinfo {author} {\bibfnamefont {A.}~\bibnamefont
  {Zippelius}},\ }\bibfield  {title} {\bibinfo {title} {Relaxational dynamics
  of the {{Edwards-Anderson}} model and the mean-field theory of
  spin-glasses},\ }\href {https://doi.org/10.1103/PhysRevB.25.6860} {\bibfield
  {journal} {\bibinfo  {journal} {Physical Review B}\ }\textbf {\bibinfo
  {volume} {25}},\ \bibinfo {pages} {6860} (\bibinfo {year}
  {1982})}\BibitemShut {NoStop}%
\bibitem [{\citenamefont {Altieri}\ \emph {et~al.}(2020)\citenamefont
  {Altieri}, \citenamefont {Biroli},\ and\ \citenamefont
  {Cammarota}}]{altieri2020}%
  \BibitemOpen
  \bibfield  {author} {\bibinfo {author} {\bibfnamefont {A.}~\bibnamefont
  {Altieri}}, \bibinfo {author} {\bibfnamefont {G.}~\bibnamefont {Biroli}},\
  and\ \bibinfo {author} {\bibfnamefont {C.}~\bibnamefont {Cammarota}},\
  }\bibfield  {title} {\bibinfo {title} {Dynamical mean-field theory and aging
  dynamics},\ }\href {https://doi.org/10.1088/1751-8121/aba3dd} {\bibfield
  {journal} {\bibinfo  {journal} {Journal of Physics A: Mathematical and
  Theoretical}\ }\textbf {\bibinfo {volume} {53}},\ \bibinfo {pages} {375006}
  (\bibinfo {year} {2020})}\BibitemShut {NoStop}%
\bibitem [{\citenamefont {Cugliandolo}(2024)}]{cugliandolo_recent_2024}%
  \BibitemOpen
  \bibfield  {author} {\bibinfo {author} {\bibfnamefont {L.~F.}\ \bibnamefont
  {Cugliandolo}},\ }\bibfield  {title} {\bibinfo {title} {Recent {Applications}
  of {Dynamical} {Mean}-{Field} {Methods}},\ }\href
  {https://doi.org/10.1146/annurev-conmatphys-040721-022848} {\bibfield
  {journal} {\bibinfo  {journal} {Annual Review of Condensed Matter Physics}\
  }\textbf {\bibinfo {volume} {15}},\ \bibinfo {pages} {177} (\bibinfo {year}
  {2024})}\BibitemShut {NoStop}%
\bibitem [{\citenamefont {Olmeda}\ and\ \citenamefont
  {Rulands}(2023)}]{olmeda2023}%
  \BibitemOpen
  \bibfield  {author} {\bibinfo {author} {\bibfnamefont {F.}~\bibnamefont
  {Olmeda}}\ and\ \bibinfo {author} {\bibfnamefont {S.}~\bibnamefont
  {Rulands}},\ }\href@noop {} {\bibinfo {title} {Long-range interactions and
  disorder facilitate pattern formation in spatial complex systems}} (\bibinfo
  {year} {2023}),\ \Eprint {https://arxiv.org/abs/2303.12611} {arXiv:2303.12611
  [physics]} \BibitemShut {NoStop}%
\bibitem [{\citenamefont {Salvatore}\ \emph {et~al.}(2025)\citenamefont
  {Salvatore}, \citenamefont {Aguirre-López},\ and\ \citenamefont
  {Zakine}}]{salvatore_patterns_2025}%
  \BibitemOpen
  \bibfield  {author} {\bibinfo {author} {\bibfnamefont {A.}~\bibnamefont
  {Salvatore}}, \bibinfo {author} {\bibfnamefont {F.}~\bibnamefont
  {Aguirre-López}},\ and\ \bibinfo {author} {\bibfnamefont {R.}~\bibnamefont
  {Zakine}},\ }\bibfield  {title} {\bibinfo {title} {Patterns robust to
  disorder in spatially interacting generalized {Lotka}-{Volterra}
  ecosystems},\ }\href {https://doi.org/10.1103/1ccz-x9sv} {\bibfield
  {journal} {\bibinfo  {journal} {Physical Review E}\ }\textbf {\bibinfo
  {volume} {112}},\ \bibinfo {pages} {024306} (\bibinfo {year}
  {2025})}\BibitemShut {NoStop}%
\bibitem [{Note2()}]{Note2}%
  \BibitemOpen
  \bibinfo {note} {The situation could be different in the related but distinct
  model studied in \cite {pearce2020}, in which species are kept in check by
  antagonistic interactions (\enquote {kill-the-winner} dynamics) rather than
  self-limitation, and the lack of fixed points of the dynamics makes
  synchronization more difficult \cite {ghimenti_to_appear}.}\BibitemShut
  {Stop}%
\bibitem [{\citenamefont {Biroli}\ and\ \citenamefont
  {Cammarota}(2026)}]{biroli_cammarota_to_appear}%
  \BibitemOpen
  \bibfield  {author} {\bibinfo {author} {\bibfnamefont {G.}~\bibnamefont
  {Biroli}}\ and\ \bibinfo {author} {\bibfnamefont {C.}~\bibnamefont
  {Cammarota}},\ }\bibfield  {journal} {\bibinfo  {journal} {to appear}\
  }\href@noop {} {} (\bibinfo {year} {2026})\BibitemShut {NoStop}%
\bibitem [{\citenamefont {Park}\ \emph {et~al.}(2026)\citenamefont {Park},
  \citenamefont {Rogers},\ and\ \citenamefont {Baron}}]{park_extinction_2026}%
  \BibitemOpen
  \bibfield  {author} {\bibinfo {author} {\bibfnamefont {J.~I.}\ \bibnamefont
  {Park}}, \bibinfo {author} {\bibfnamefont {T.}~\bibnamefont {Rogers}},\ and\
  \bibinfo {author} {\bibfnamefont {J.~W.}\ \bibnamefont {Baron}},\ }\href
  {https://doi.org/10.48550/arXiv.2608.14416} {\bibinfo {title} {Extinction
  drives emergent metastability in complex ecosystems}} (\bibinfo {year}
  {2026}),\ \bibinfo {note} {arXiv:2608.14416 [q-bio.PE]}\BibitemShut {NoStop}%
\bibitem [{\citenamefont {Cross}\ and\ \citenamefont
  {Hohenberg}(1993)}]{Cross1993}%
  \BibitemOpen
  \bibfield  {author} {\bibinfo {author} {\bibfnamefont {M.~C.}\ \bibnamefont
  {Cross}}\ and\ \bibinfo {author} {\bibfnamefont {P.~C.}\ \bibnamefont
  {Hohenberg}},\ }\bibfield  {title} {\bibinfo {title} {Pattern formation
  outside of equilibrium},\ }\href {https://doi.org/10.1103/RevModPhys.65.851}
  {\bibfield  {journal} {\bibinfo  {journal} {Reviews of Modern Physics}\
  }\textbf {\bibinfo {volume} {65}},\ \bibinfo {pages} {851} (\bibinfo {year}
  {1993})}\BibitemShut {NoStop}%
\bibitem [{\citenamefont {Garcia~Lorenzana}\ \emph {et~al.}(2026)\citenamefont
  {Garcia~Lorenzana}, \citenamefont {Seara},\ and\ \citenamefont
  {Vitelli}}]{animation_zenodo}%
  \BibitemOpen
  \bibfield  {author} {\bibinfo {author} {\bibfnamefont {G.}~\bibnamefont
  {Garcia~Lorenzana}}, \bibinfo {author} {\bibfnamefont {D.}~\bibnamefont
  {Seara}},\ and\ \bibinfo {author} {\bibfnamefont {V.}~\bibnamefont
  {Vitelli}},\ }\href {https://doi.org/10.5281/zenodo.25393368} {\bibinfo
  {title} {Animations for "interspecies taxis promotes diversity"}},\ \bibinfo
  {howpublished} {Zenodo} (\bibinfo {year} {2026}),\ \bibinfo {note}
  {animation}\BibitemShut {NoStop}%
\bibitem [{\citenamefont {Allesina}\ and\ \citenamefont
  {Tang}(2012)}]{allesina2012}%
  \BibitemOpen
  \bibfield  {author} {\bibinfo {author} {\bibfnamefont {S.}~\bibnamefont
  {Allesina}}\ and\ \bibinfo {author} {\bibfnamefont {S.}~\bibnamefont
  {Tang}},\ }\bibfield  {title} {\bibinfo {title} {Stability criteria for
  complex ecosystems},\ }\href {https://doi.org/10.1038/nature10832} {\bibfield
   {journal} {\bibinfo  {journal} {Nature}\ }\textbf {\bibinfo {volume}
  {483}},\ \bibinfo {pages} {205} (\bibinfo {year} {2012})}\BibitemShut
  {NoStop}%
\bibitem [{\citenamefont {Bunin}(2016)}]{bunin2016}%
  \BibitemOpen
  \bibfield  {author} {\bibinfo {author} {\bibfnamefont {G.}~\bibnamefont
  {Bunin}},\ }\href@noop {} {\bibinfo {title} {Interaction patterns and
  diversity in assembled ecological communities}} (\bibinfo {year} {2016}),\
  \Eprint {https://arxiv.org/abs/1607.04734} {arXiv:1607.04734 [cond-mat,
  physics:physics, q-bio]} \BibitemShut {NoStop}%
\bibitem [{\citenamefont {Galla}(2018)}]{galla2018}%
  \BibitemOpen
  \bibfield  {author} {\bibinfo {author} {\bibfnamefont {T.}~\bibnamefont
  {Galla}},\ }\bibfield  {title} {\bibinfo {title} {Dynamically evolved
  community size and stability of random {{Lotka-Volterra}} ecosystems},\
  }\href {https://doi.org/10.1209/0295-5075/123/48004} {\bibfield  {journal}
  {\bibinfo  {journal} {EPL}\ }\textbf {\bibinfo {volume} {123}},\ \bibinfo
  {pages} {48004} (\bibinfo {year} {2018})},\ \Eprint
  {https://arxiv.org/abs/1808.06660} {arXiv:1808.06660} \BibitemShut {NoStop}%
\bibitem [{\citenamefont {Whittaker}(1975)}]{whittaker1975}%
  \BibitemOpen
  \bibfield  {author} {\bibinfo {author} {\bibfnamefont {R.~H.}\ \bibnamefont
  {Whittaker}},\ }\href@noop {} {\emph {\bibinfo {title} {Communities and
  Ecosystems}}},\ \bibinfo {edition} {2nd}\ ed.\ (\bibinfo  {publisher}
  {Macmillan USA},\ \bibinfo {address} {New York},\ \bibinfo {year}
  {1975})\BibitemShut {NoStop}%
\bibitem [{\citenamefont {McGill}\ \emph {et~al.}(2007)\citenamefont {McGill},
  \citenamefont {Etienne}, \citenamefont {Gray}, \citenamefont {Alonso},
  \citenamefont {Anderson}, \citenamefont {Benecha}, \citenamefont {Dornelas},
  \citenamefont {Enquist}, \citenamefont {Green}, \citenamefont {He},
  \citenamefont {Hurlbert}, \citenamefont {Magurran}, \citenamefont {Marquet},
  \citenamefont {Maurer}, \citenamefont {Ostling}, \citenamefont {Soykan},
  \citenamefont {Ugland},\ and\ \citenamefont {White}}]{mcgill_species_2007}%
  \BibitemOpen
  \bibfield  {author} {\bibinfo {author} {\bibfnamefont {B.~J.}\ \bibnamefont
  {McGill}}, \bibinfo {author} {\bibfnamefont {R.~S.}\ \bibnamefont {Etienne}},
  \bibinfo {author} {\bibfnamefont {J.~S.}\ \bibnamefont {Gray}}, \bibinfo
  {author} {\bibfnamefont {D.}~\bibnamefont {Alonso}}, \bibinfo {author}
  {\bibfnamefont {M.~J.}\ \bibnamefont {Anderson}}, \bibinfo {author}
  {\bibfnamefont {H.~K.}\ \bibnamefont {Benecha}}, \bibinfo {author}
  {\bibfnamefont {M.}~\bibnamefont {Dornelas}}, \bibinfo {author}
  {\bibfnamefont {B.~J.}\ \bibnamefont {Enquist}}, \bibinfo {author}
  {\bibfnamefont {J.~L.}\ \bibnamefont {Green}}, \bibinfo {author}
  {\bibfnamefont {F.}~\bibnamefont {He}}, \bibinfo {author} {\bibfnamefont
  {A.~H.}\ \bibnamefont {Hurlbert}}, \bibinfo {author} {\bibfnamefont {A.~E.}\
  \bibnamefont {Magurran}}, \bibinfo {author} {\bibfnamefont {P.~A.}\
  \bibnamefont {Marquet}}, \bibinfo {author} {\bibfnamefont {B.~A.}\
  \bibnamefont {Maurer}}, \bibinfo {author} {\bibfnamefont {A.}~\bibnamefont
  {Ostling}}, \bibinfo {author} {\bibfnamefont {C.~U.}\ \bibnamefont {Soykan}},
  \bibinfo {author} {\bibfnamefont {K.~I.}\ \bibnamefont {Ugland}},\ and\
  \bibinfo {author} {\bibfnamefont {E.~P.}\ \bibnamefont {White}},\ }\bibfield
  {title} {\bibinfo {title} {Species abundance distributions: moving beyond
  single prediction theories to integration within an ecological framework},\
  }\href {https://doi.org/10.1111/j.1461-0248.2007.01094.x} {\bibfield
  {journal} {\bibinfo  {journal} {Ecology Letters}\ }\textbf {\bibinfo {volume}
  {10}},\ \bibinfo {pages} {995} (\bibinfo {year} {2007})}\BibitemShut
  {NoStop}%
\bibitem [{\citenamefont {Grilli}(2020)}]{grilli2020}%
  \BibitemOpen
  \bibfield  {author} {\bibinfo {author} {\bibfnamefont {J.}~\bibnamefont
  {Grilli}},\ }\bibfield  {title} {\bibinfo {title} {Macroecological laws
  describe variation and diversity in microbial communities},\ }\href
  {https://doi.org/10.1038/s41467-020-18529-y} {\bibfield  {journal} {\bibinfo
  {journal} {Nature Communications}\ }\textbf {\bibinfo {volume} {11}},\
  \bibinfo {pages} {4743} (\bibinfo {year} {2020})}\BibitemShut {NoStop}%
\bibitem [{\citenamefont {{Ser-Giacomi}}\ \emph {et~al.}(2018)\citenamefont
  {{Ser-Giacomi}}, \citenamefont {Zinger}, \citenamefont {Malviya},
  \citenamefont {De~Vargas}, \citenamefont {Karsenti}, \citenamefont {Bowler},\
  and\ \citenamefont {De~Monte}}]{ser-giacomi2018}%
  \BibitemOpen
  \bibfield  {author} {\bibinfo {author} {\bibfnamefont {E.}~\bibnamefont
  {{Ser-Giacomi}}}, \bibinfo {author} {\bibfnamefont {L.}~\bibnamefont
  {Zinger}}, \bibinfo {author} {\bibfnamefont {S.}~\bibnamefont {Malviya}},
  \bibinfo {author} {\bibfnamefont {C.}~\bibnamefont {De~Vargas}}, \bibinfo
  {author} {\bibfnamefont {E.}~\bibnamefont {Karsenti}}, \bibinfo {author}
  {\bibfnamefont {C.}~\bibnamefont {Bowler}},\ and\ \bibinfo {author}
  {\bibfnamefont {S.}~\bibnamefont {De~Monte}},\ }\bibfield  {title} {\bibinfo
  {title} {Ubiquitous abundance distribution of non-dominant plankton across
  the global ocean},\ }\href {https://doi.org/10.1038/s41559-018-0587-2}
  {\bibfield  {journal} {\bibinfo  {journal} {Nature Ecology \& Evolution}\
  }\textbf {\bibinfo {volume} {2}},\ \bibinfo {pages} {1243} (\bibinfo {year}
  {2018})}\BibitemShut {NoStop}%
\bibitem [{\citenamefont {Taylor}(1961)}]{taylor_aggregation_1961}%
  \BibitemOpen
  \bibfield  {author} {\bibinfo {author} {\bibfnamefont {L.~R.}\ \bibnamefont
  {Taylor}},\ }\bibfield  {title} {\bibinfo {title} {Aggregation, {Variance}
  and the {Mean}},\ }\href {https://doi.org/10.1038/189732a0} {\bibfield
  {journal} {\bibinfo  {journal} {Nature}\ }\textbf {\bibinfo {volume} {189}},\
  \bibinfo {pages} {732} (\bibinfo {year} {1961})}\BibitemShut {NoStop}%
\bibitem [{\citenamefont {Marquet}\ \emph {et~al.}(2005)\citenamefont
  {Marquet}, \citenamefont {Quiñones}, \citenamefont {Abades}, \citenamefont
  {Labra}, \citenamefont {Tognelli}, \citenamefont {Arim},\ and\ \citenamefont
  {Rivadeneira}}]{marquet_scaling_2005}%
  \BibitemOpen
  \bibfield  {author} {\bibinfo {author} {\bibfnamefont {P.~A.}\ \bibnamefont
  {Marquet}}, \bibinfo {author} {\bibfnamefont {R.~A.}\ \bibnamefont
  {Quiñones}}, \bibinfo {author} {\bibfnamefont {S.}~\bibnamefont {Abades}},
  \bibinfo {author} {\bibfnamefont {F.}~\bibnamefont {Labra}}, \bibinfo
  {author} {\bibfnamefont {M.}~\bibnamefont {Tognelli}}, \bibinfo {author}
  {\bibfnamefont {M.}~\bibnamefont {Arim}},\ and\ \bibinfo {author}
  {\bibfnamefont {M.}~\bibnamefont {Rivadeneira}},\ }\bibfield  {title}
  {\bibinfo {title} {Scaling and power-laws in ecological systems},\ }\href
  {https://doi.org/10.1242/jeb.01588} {\bibfield  {journal} {\bibinfo
  {journal} {Journal of Experimental Biology}\ }\textbf {\bibinfo {volume}
  {208}},\ \bibinfo {pages} {1749} (\bibinfo {year} {2005})}\BibitemShut
  {NoStop}%
\bibitem [{\citenamefont {Anderson}\ \emph {et~al.}(1982)\citenamefont
  {Anderson}, \citenamefont {Gordon}, \citenamefont {Crawley},\ and\
  \citenamefont {Hassell}}]{anderson_variability_1982}%
  \BibitemOpen
  \bibfield  {author} {\bibinfo {author} {\bibfnamefont {R.~M.}\ \bibnamefont
  {Anderson}}, \bibinfo {author} {\bibfnamefont {D.~M.}\ \bibnamefont
  {Gordon}}, \bibinfo {author} {\bibfnamefont {M.~J.}\ \bibnamefont
  {Crawley}},\ and\ \bibinfo {author} {\bibfnamefont {M.~P.}\ \bibnamefont
  {Hassell}},\ }\bibfield  {title} {\bibinfo {title} {Variability in the
  abundance of animal and plant species},\ }\href
  {https://doi.org/10.1038/296245a0} {\bibfield  {journal} {\bibinfo  {journal}
  {Nature}\ }\textbf {\bibinfo {volume} {296}},\ \bibinfo {pages} {245}
  (\bibinfo {year} {1982})}\BibitemShut {NoStop}%
\bibitem [{\citenamefont {Barbier}\ \emph {et~al.}(2021)\citenamefont
  {Barbier}, \citenamefont {De~Mazancourt}, \citenamefont {Loreau},\ and\
  \citenamefont {Bunin}}]{barbier2021}%
  \BibitemOpen
  \bibfield  {author} {\bibinfo {author} {\bibfnamefont {M.}~\bibnamefont
  {Barbier}}, \bibinfo {author} {\bibfnamefont {C.}~\bibnamefont
  {De~Mazancourt}}, \bibinfo {author} {\bibfnamefont {M.}~\bibnamefont
  {Loreau}},\ and\ \bibinfo {author} {\bibfnamefont {G.}~\bibnamefont
  {Bunin}},\ }\bibfield  {title} {\bibinfo {title} {Fingerprints of
  {{High-Dimensional Coexistence}} in {{Complex Ecosystems}}},\ }\href
  {https://doi.org/10.1103/PhysRevX.11.011009} {\bibfield  {journal} {\bibinfo
  {journal} {Physical Review X}\ }\textbf {\bibinfo {volume} {11}},\ \bibinfo
  {pages} {11009} (\bibinfo {year} {2021})}\BibitemShut {NoStop}%
\bibitem [{Note3()}]{Note3}%
  \BibitemOpen
  \bibinfo {note} {The fractional Hill number of order 1 is the exponential of
  the Shannon entropy, divided by the number of species in the pool: $D_1(x) =
  \exp \left (-\DOTSB \sum@ \slimits@ _{i=1}^{S} p_i(x)\ln p_i(x)\right ) /
  S$,\\ $p_i(x) = \rho _i(x) / \left (\DOTSB \sum@ \slimits@ _{j=1}^{S}\rho
  _j(x) \right )$~\cite {chao_phylogenetic_2016,
  hill_diversity_1973}.}\BibitemShut {Stop}%
\bibitem [{\citenamefont {Ghimenti}\ and\ \citenamefont
  {Fisher}(2026)}]{ghimenti_to_appear}%
  \BibitemOpen
  \bibfield  {author} {\bibinfo {author} {\bibfnamefont {F.}~\bibnamefont
  {Ghimenti}}\ and\ \bibinfo {author} {\bibfnamefont {D.}~\bibnamefont
  {Fisher}},\ }\bibfield  {journal} {\bibinfo  {journal} {to appear}\
  }\href@noop {} {} (\bibinfo {year} {2026})\BibitemShut {NoStop}%
\bibitem [{\citenamefont {Chao}\ \emph {et~al.}(2016)\citenamefont {Chao},
  \citenamefont {Chiu},\ and\ \citenamefont {Jost}}]{chao_phylogenetic_2016}%
  \BibitemOpen
  \bibfield  {author} {\bibinfo {author} {\bibfnamefont {A.}~\bibnamefont
  {Chao}}, \bibinfo {author} {\bibfnamefont {C.-H.}\ \bibnamefont {Chiu}},\
  and\ \bibinfo {author} {\bibfnamefont {L.}~\bibnamefont {Jost}},\ }\bibfield
  {title} {\bibinfo {title} {Phylogenetic {Diversity} {Measures} and {Their}
  {Decomposition}: {A} {Framework} {Based} on {Hill} {Numbers}},\ }in\ \href
  {https://doi.org/10.1007/978-3-319-22461-9_8} {\emph {\bibinfo {booktitle}
  {Biodiversity {Conservation} and {Phylogenetic} {Systematics}: {Preserving}
  our evolutionary heritage in an extinction crisis}}},\ \bibinfo {editor}
  {edited by\ \bibinfo {editor} {\bibfnamefont {R.}~\bibnamefont {Pellens}}\
  and\ \bibinfo {editor} {\bibfnamefont {P.}~\bibnamefont {Grandcolas}}}\
  (\bibinfo  {publisher} {Springer International Publishing},\ \bibinfo
  {address} {Cham},\ \bibinfo {year} {2016})\ pp.\ \bibinfo {pages}
  {141--172}\BibitemShut {NoStop}%
\bibitem [{\citenamefont {Hill}(1973)}]{hill_diversity_1973}%
  \BibitemOpen
  \bibfield  {author} {\bibinfo {author} {\bibfnamefont {M.~O.}\ \bibnamefont
  {Hill}},\ }\bibfield  {title} {\bibinfo {title} {Diversity and {Evenness}:
  {A} {Unifying} {Notation} and {Its} {Consequences}},\ }\href
  {https://doi.org/10.2307/1934352} {\bibfield  {journal} {\bibinfo  {journal}
  {Ecology}\ }\textbf {\bibinfo {volume} {54}},\ \bibinfo {pages} {427}
  (\bibinfo {year} {1973})}\BibitemShut {NoStop}%
\bibitem [{\citenamefont {Hohenberg}\ and\ \citenamefont
  {Halperin}(1977)}]{hohenberg1977}%
  \BibitemOpen
  \bibfield  {author} {\bibinfo {author} {\bibfnamefont {P.~C.}\ \bibnamefont
  {Hohenberg}}\ and\ \bibinfo {author} {\bibfnamefont {B.~I.}\ \bibnamefont
  {Halperin}},\ }\bibfield  {title} {\bibinfo {title} {Theory of dynamic
  critical phenomena},\ }\href {https://doi.org/10.1103/RevModPhys.49.435}
  {\bibfield  {journal} {\bibinfo  {journal} {Reviews of Modern Physics}\
  }\textbf {\bibinfo {volume} {49}},\ \bibinfo {pages} {435} (\bibinfo {year}
  {1977})}\BibitemShut {NoStop}%
\bibitem [{\citenamefont {Altieri}\ \emph {et~al.}(2021)\citenamefont
  {Altieri}, \citenamefont {Roy}, \citenamefont {Cammarota},\ and\
  \citenamefont {Biroli}}]{altieri2021}%
  \BibitemOpen
  \bibfield  {author} {\bibinfo {author} {\bibfnamefont {A.}~\bibnamefont
  {Altieri}}, \bibinfo {author} {\bibfnamefont {F.}~\bibnamefont {Roy}},
  \bibinfo {author} {\bibfnamefont {C.}~\bibnamefont {Cammarota}},\ and\
  \bibinfo {author} {\bibfnamefont {G.}~\bibnamefont {Biroli}},\ }\bibfield
  {title} {\bibinfo {title} {Properties of {{Equilibria}} and {{Glassy Phases}}
  of the {{Random Lotka-Volterra Model}} with {{Demographic Noise}}},\ }\href
  {https://doi.org/10.1103/PhysRevLett.126.258301} {\bibfield  {journal}
  {\bibinfo  {journal} {Physical Review Letters}\ }\textbf {\bibinfo {volume}
  {126}},\ \bibinfo {pages} {258301} (\bibinfo {year} {2021})}\BibitemShut
  {NoStop}%
\bibitem [{\citenamefont {Ros}\ \emph {et~al.}(2023{\natexlab{a}})\citenamefont
  {Ros}, \citenamefont {Roy}, \citenamefont {Biroli},\ and\ \citenamefont
  {Bunin}}]{ros2023}%
  \BibitemOpen
  \bibfield  {author} {\bibinfo {author} {\bibfnamefont {V.}~\bibnamefont
  {Ros}}, \bibinfo {author} {\bibfnamefont {F.}~\bibnamefont {Roy}}, \bibinfo
  {author} {\bibfnamefont {G.}~\bibnamefont {Biroli}},\ and\ \bibinfo {author}
  {\bibfnamefont {G.}~\bibnamefont {Bunin}},\ }\href@noop {} {\bibinfo {title}
  {Quenched complexity of equilibria for asymmetric {{Generalized
  Lotka-Volterra}} equations}} (\bibinfo {year} {2023}{\natexlab{a}}),\ \Eprint
  {https://arxiv.org/abs/2304.05284} {arXiv:2304.05284 [cond-mat]} \BibitemShut
  {NoStop}%
\bibitem [{\citenamefont {Ros}\ \emph {et~al.}(2023{\natexlab{b}})\citenamefont
  {Ros}, \citenamefont {Roy}, \citenamefont {Biroli}, \citenamefont {Bunin},\
  and\ \citenamefont {Turner}}]{ros2023a}%
  \BibitemOpen
  \bibfield  {author} {\bibinfo {author} {\bibfnamefont {V.}~\bibnamefont
  {Ros}}, \bibinfo {author} {\bibfnamefont {F.}~\bibnamefont {Roy}}, \bibinfo
  {author} {\bibfnamefont {G.}~\bibnamefont {Biroli}}, \bibinfo {author}
  {\bibfnamefont {G.}~\bibnamefont {Bunin}},\ and\ \bibinfo {author}
  {\bibfnamefont {A.~M.}\ \bibnamefont {Turner}},\ }\bibfield  {title}
  {\bibinfo {title} {Generalized {{Lotka-Volterra Equations}} with {{Random}},
  {{Nonreciprocal Interactions}}: {{The Typical Number}} of {{Equilibria}}},\
  }\href {https://doi.org/10.1103/PhysRevLett.130.257401} {\bibfield  {journal}
  {\bibinfo  {journal} {Physical Review Letters}\ }\textbf {\bibinfo {volume}
  {130}},\ \bibinfo {pages} {257401} (\bibinfo {year}
  {2023}{\natexlab{b}})}\BibitemShut {NoStop}%
\bibitem [{Note4()}]{Note4}%
  \BibitemOpen
  \bibinfo {note} {At finite $S$, a small fraction of runs (5\% at $S=1000$,
  3\% at $S=2000$) reach an oscillating state, but this fraction goes to 0
  increasing the number of species.}\BibitemShut {Stop}%
\bibitem [{\citenamefont {Roy}\ \emph {et~al.}(2019)\citenamefont {Roy},
  \citenamefont {Biroli}, \citenamefont {Bunin},\ and\ \citenamefont
  {Cammarota}}]{roy2019}%
  \BibitemOpen
  \bibfield  {author} {\bibinfo {author} {\bibfnamefont {F.}~\bibnamefont
  {Roy}}, \bibinfo {author} {\bibfnamefont {G.}~\bibnamefont {Biroli}},
  \bibinfo {author} {\bibfnamefont {G.}~\bibnamefont {Bunin}},\ and\ \bibinfo
  {author} {\bibfnamefont {C.}~\bibnamefont {Cammarota}},\ }\bibfield  {title}
  {\bibinfo {title} {Numerical implementation of dynamical mean field theory
  for disordered systems: Application to the {{Lotka}}--{{Volterra}} model of
  ecosystems},\ }\href {https://doi.org/10.1088/1751-8121/ab1f32} {\bibfield
  {journal} {\bibinfo  {journal} {Journal of Physics A: Mathematical and
  Theoretical}\ }\textbf {\bibinfo {volume} {52}},\ \bibinfo {pages} {484001}
  (\bibinfo {year} {2019})}\BibitemShut {NoStop}%
\bibitem [{\citenamefont {Galla}(2024)}]{galla2024}%
  \BibitemOpen
  \bibfield  {author} {\bibinfo {author} {\bibfnamefont {T.}~\bibnamefont
  {Galla}},\ }\href {https://doi.org/10.48550/arXiv.2405.14289} {\bibinfo
  {title} {Generating-functional analysis of random {{Lotka-Volterra}} systems:
  {{A}} step-by-step guide}} (\bibinfo {year} {2024}),\ \bibinfo {note}
  {comment: 81 pages, 8 figures},\ \Eprint {https://arxiv.org/abs/2405.14289}
  {arXiv:2405.14289 [cond-mat]} \BibitemShut {NoStop}%
\bibitem [{\citenamefont {Zhu}\ \emph {et~al.}(1999)\citenamefont {Zhu},
  \citenamefont {Chen}, \citenamefont {Shen},\ and\ \citenamefont
  {Tikare}}]{Zhu1999}%
  \BibitemOpen
  \bibfield  {author} {\bibinfo {author} {\bibfnamefont {J.}~\bibnamefont
  {Zhu}}, \bibinfo {author} {\bibfnamefont {L.-Q.}\ \bibnamefont {Chen}},
  \bibinfo {author} {\bibfnamefont {J.}~\bibnamefont {Shen}},\ and\ \bibinfo
  {author} {\bibfnamefont {V.}~\bibnamefont {Tikare}},\ }\bibfield  {title}
  {\bibinfo {title} {Coarsening kinetics from a variable-mobility cahn-hilliard
  equation: Application of a semi-implicit fourier spectral method},\ }\href
  {https://doi.org/10.1103/physreve.60.3564} {\bibfield  {journal} {\bibinfo
  {journal} {Physical Review E}\ }\textbf {\bibinfo {volume} {60}},\ \bibinfo
  {pages} {3564} (\bibinfo {year} {1999})}\BibitemShut {NoStop}%
\end{thebibliography}%

\appendix

\section{End Matter}

\textit{Tactic interactions from linearization of a utility function --- }
If the density $\rho_i$ is advected by a velocity field $\mathbf{v}_i$, a term $-\nabla\cdot\left(\rho_i \mathbf{v}_i\right)$ is introduced to its dynamics.
We assume that $\mathbf{v}_i = v_0 \nabla \pi_i$, where $v_0$ is some basal velocity and $\pi_i = \pi_i(\vec{\rho}\,)$ is the utility function of species $i$.
The utility function quantifies the rating species $i$ gives to a location with composition $\vec{\rho}$.
Thus, we assume that species move up the gradient of their utility, towards more favorable communities.
The advection velocity then becomes
\begin{align*}
    \mathbf{v}_i = v_0 \nabla \pi_i
    = v_0 \sum_{j} \dfrac{\partial \pi_i}{\partial \rho_j} \nabla \rho_j.
\end{align*}
If we Taylor expand $\pi_i$ around some value $\vec{\rho}\,^*$, we have
$$
\pi_i(\vec{\rho}) = \pi_i (\vec{\rho}\,^*) - \sum_{k} \tilde{T}_{ik} \left( \rho_k - \rho^*_k \right) + \mathcal{O}\left( (\rho - \rho^*)^2 \right),
$$
where we have defined $\widetilde{T}_{ik} = -(\partial \pi_i / \partial \rho_k)\vert_{\vec{\rho}\,^*}$ so that $\widetilde T_{ik}>0$ if the presence of species $k$ decreases the utility of species $i$, for consistency with the standard convention for ecological interactions.
Stopping the expansion at linear order, $\partial \pi_i/\partial \rho_j = -\tilde{T}_{ij}$.
Defining $T_{ij} \equiv v_0 \widetilde{T}_{ij}$, our advection velocity becomes
\begin{equation*}
    \mathbf{v}_i =  -\sum_j T_{ij}  \nabla \rho_j,
\end{equation*}
as seen in Eq.~\eqref{eq:themodel}.
Given our sign convention, species $i$ moves away from species $j$ if $T_{ij}>0$ and towards it if $T_{ij}<0$ (similar to the effect of a positive or negative diffusion coefficient).
Taking $\pi_i= -\sum_j\alpha_{ij}\rho_j$ leads to $T_{ij}= v_0\alpha_{ij}$, which can be obtained setting $r=1$, $\mu_T=v_0\mu_\alpha$ and $\sigma_T=v_0\sigma_\alpha$.

\textit{Stabilizing term --- }
Consider a free energy that penalizes gradients:
\begin{equation}
F = \int dx \ f(\vec{\rho}\,) +\sum_i \dfrac{\Gamma}{2}  |\nabla \rho_i|^2
\end{equation}
where $f(\vec{\rho}\,)$ is some function of the densities and $\Gamma$ is a surface tension. A simple, equilibrium equation of motion that conserves the total density, enforcing positivity of $\rho_i$, is the Model B dynamics in the Hohenberg-Halperin classification \cite{hohenberg1977}:
\begin{align}
     \partial_t \rho_i = -\nabla \cdot (\rho_i \nabla \mu_i), \quad
    \text{with }\mu_i = - \dfrac{\delta F}{\delta \rho_i}
\end{align}
In this case, our equation of motion becomes
\begin{equation}
    \partial_t \rho_i = \nabla \cdot \left(\rho_i \nabla \left[\frac{ \partial f}{\partial \rho_i} -  \Gamma \nabla^2 \rho_i \right] \right)
\end{equation}
Thus, the term proportional to $k^4$ has the form $\Gamma\nabla\cdot\left( \rho_i \nabla^3 \rho_i \right)$, where $\nabla^3 \equiv \nabla \nabla^2$ is the gradient of the Laplacian.
Motivated by this equilibrium, density-conserving derivation, we add this regularizing term to our out-of-equilibrium Lotka-Volterra dynamics.

\begin{figure}[htbp]
    \centering
    \includegraphics[width=\linewidth]{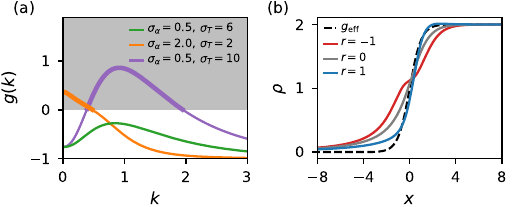}
    \caption{(a) Function that determines the stability of the unique fixed point phase (Eq. \eqref{eq:stabilityconditionEM}) for various values of $\sigma_T$ and $\sigma_\alpha$.
    All modes above $g(k)=0$ (in gray) are linearly unstable. $r=1$. (b) Steady state profile of the density in the simplified model \eqref{eq:themodel_geffEM}, with $g_{eff}= 1+\tanh(x)$ and $\frac{\sigma_T}{\sigma_\alpha}=1$, for three different values of $r$.}
    \label{fig:steady_state_geff}
\end{figure}

\begin{figure*}[t!]
    \centering
    \includegraphics[width=0.9\linewidth]{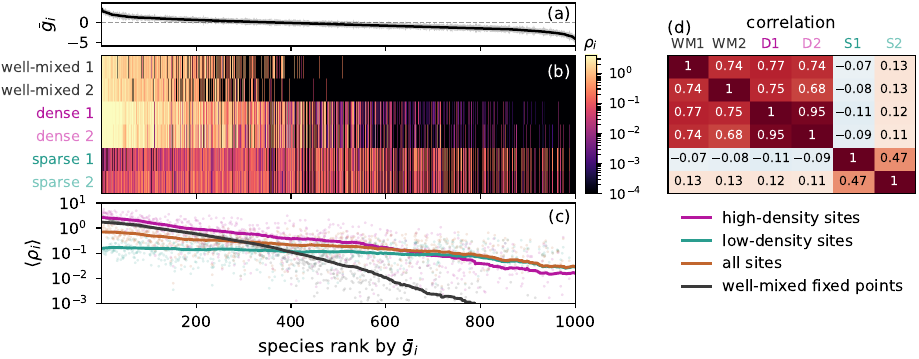}
    \caption{(a) Sorted values of mean invasion growth rate $\bar{g}_i= 1- \sum_j\alpha_{ij}\bar N_j$, where $\bar N_j$ is an average over 640 fixed points reached by the well-mixed dynamics. (b) Density of species in two fixed points reached by the well-mixed dynamics, in two high-density sites, and in two low-density sites.  (c) Density of species, averaged over high-density sites, low-density sites, all sites, and fixed points reached by the well-mixed dynamics, versus species rank.
    (d) Correlations between the six compositions. $\sigma_\alpha=2$, $\sigma_T=6$, $r=1$.}
    \label{fig:composition_barcode}
\end{figure*}

\textit{Instability condition --- }
We here sketch the derivation of the instability condition, more details can be found in the SM.
We perturb the fixed point with a weak, white, environmental noise, denoted by $\zeta(x, t)$, with correlations $\langle \zeta(x, t) \zeta(x', t')\rangle= \epsilon \delta (x-x')\delta (t-t')$, $\epsilon\ll 1$.
This will generate small fluctuations $\delta \xi_\alpha$, $\delta\xi_T$ of the self-consistent noises, in addition to the constant part of the ecological one $z\sqrt{C_\infty}$.
If the fixed point is stable, extinct species will remain so and will not contribute to fluctuations.
We linearize the dynamics of non-extinct species around the fixed point:
\begin{align}
\begin{split}
    	\delta \dot{ \rho} =& \rho^*\left(-\delta \rho- \sigma_\alpha \delta\xi_\alpha + \zeta \right) + \rho^*\nabla^2 (\sigma_T\delta\xi_T) + \\ &+D\nabla^2\delta \rho - \Gamma \rho^* \nabla^4 \delta \rho\ ,
\end{split}
\end{align}
where $\delta \rho=\rho-\rho^*$.
We Fourier transform the linearized equation and solve for $\delta \tilde \rho$:
\begin{align}
\label{eq:dnomega}
\delta  \tilde \rho &= \frac{ -\sigma_\alpha \delta\tilde \xi_\alpha - k^2 \sigma_T\delta\tilde \xi_T + \tilde \zeta }{\frac{i\omega +k^2 D+ k^4\Gamma \rho^*}{\rho^*}+1 } \ .
\end{align}

Self-consistently solving for the second moment of $\delta \tilde \rho$, we find
\begin{align}
\overline{\langle|\delta \tilde \rho|^2\rangle} =\frac{ \epsilon}{\frac{1}{f(k,\omega)\phi}-(\sigma_\alpha^2 +k^4\sigma_T^2 +2r k^2 \sigma_\alpha \sigma_T) } ,
\end{align}
where
\begin{align}
    f(k,\omega)=\overline{\frac{(\rho^*)^2}{\omega^2 +\left(k^2 D+ k^4\Gamma \rho^*+\rho^*\right)^2 }}^+\,,
\end{align}
and $\overline{\,\cdot\,}^{+}$ indicates an average over non extinct species.
$f$ is maximal for $\omega=0$, so the most unstable modes are static.
The second moment diverges when
\begin{align}
g(k)= \phi f(k,0)(\sigma_\alpha^2 +k^4\sigma_T^2 +2r k^2\sigma_\alpha \sigma_T) -1 = 0 \label{eq:stabilityconditionEM}
\end{align}

At $k=\omega = 0$, $f =1$ and Eq.~\eqref{eq:stabilityconditionEM} reduces to the May bound, $\sigma_\alpha^2\phi=1$.
A finite-$k$ instability (patterns) appears when $g(k)$ first vanishes at $k^*\neq 0$ (see Fig. \ref{fig:steady_state_geff}a).
For $\sigma_\alpha=0$, $\rho^*=h=\frac{1}{\mu_\alpha+1}$, $\sigma_T^c=D(\mu_\alpha+1)+2\sqrt{\Gamma}$, and $k^*=\Gamma^{-1/4}$.

\textit{Dynamics in a fixed heterogeneous landscape --- }
To get a qualitative understanding of the effect of the sign of $r$, we can consider the simplified model:
\begin{align}
    \begin{split}
    \label{eq:themodel_geffEM}
    \dot \rho =\rho \left(g_{eff}(x)-\rho\right)+ D\nabla^2\rho-r\frac{\sigma_T}{\sigma_\alpha} \nabla \cdot \left(\rho \nabla g_{eff}\right)
    \end{split}
\end{align}
For a given profile of the local carrying capacity $g_{eff}$, the steady state density profile is steeper if the density is advected towards high $g_{eff}$ regions ($r>0$), than if it tends to move towards low $g_{eff}$ regions ($r<0$), see Fig. \ref{fig:steady_state_geff}b.

\begin{figure}
    \centering
    \includegraphics[width=\linewidth]{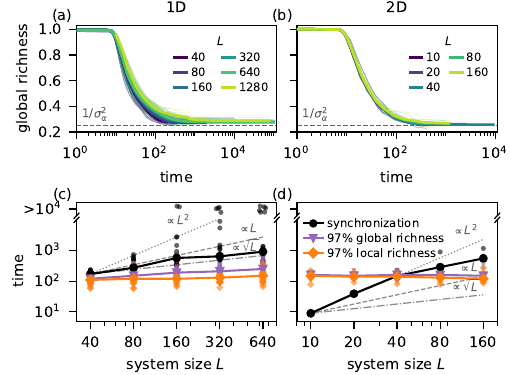}
    \caption{Top: decay of global richness over time in a 1D (a) and 2D (b) Lotka-Volterra model, with no taxis and no regularizing term ($\sigma_T=0$, $\Gamma=0$), for different system sizes. The dependence on system size is weak in 1D (slower than $\sqrt L$) and absent in 2D (c, d); there is no clear dependence on the number of species $S$. Synchronization (time at which $\langle|\rho_i(x,t)-\langle\rho_i\rangle_x|\rangle_{i,x}<5\cdot 10^{-4}$) is slower and its timescale does depend on system size, but not exponentially as in a fully connected system. Lines indicate median values.}
    \label{fig:sync_LV}
\end{figure}

\textit{Compositions comparison --- }
The number of fixed points of the well-mixed dynamics scales exponentially with the number of species \cite{altieri2021, ros2023, ros2023a}. Running direct simulations starting from 640 random initial conditions, the dynamics always converges to a distinct low diversity fixed point \footnote{At finite $S$, a small fraction of runs (5\% at $S=1000$, 3\% at $S=2000$) reach an oscillating state, but this fraction goes to 0 increasing the number of species.}. However, the compositions of these fixed points are strongly correlated (mean Pearson correlation 0.6): out of 1000 species, 1\% are present in all fixed points, and 30\% extinct in all of them.
Differences between species are apparent from the mean invasion growth rates, $\bar{g}_i= 1- \sum_j\alpha_{ij}\bar N_j$, where $\bar N_j$ is an average over 640 fixed points reached by the well-mixed dynamics, which range between -2.6 for bad competitors and 1.5 for good ones (Fig. \ref{fig:composition_barcode}a), with typical values of the standard deviation for each species across fixed points around 0.7.
The mean invasion growth rate also predicts the behavior in the patterned state of the spatial system with taxis: species with high mean invasion growth rates dominate the high density regions, with densities that are about $50\%$ larger than they would typically be in a well-mixed fixed point, whereas they are strongly depleted in low density regions, whose composition correlates much less with $\bar g_i$ (Fig. \ref{fig:composition_barcode}c).

\begin{figure}
    \centering
    \includegraphics[width=\linewidth]{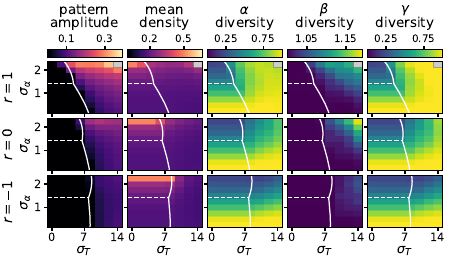}
    \caption{Steady states of the 1D model across parameter space. Columns, from left: pattern amplitude, mean density, and $\alpha$, $\beta$ and $\gamma$ diversity, as functions of the heterogeneity of taxis $\sigma_T$ and of ecological interactions $\sigma_\alpha$, for adaptive ($r=1$, top), random ($r=0$, middle) and anti-adaptive ($r=-1$, bottom) taxis. Pattern amplitude is $\langle|\rho_i-\langle\rho_i\rangle_x|\rangle_{i,x}$ and mean density is $\langle\rho_i\rangle_{i,x}$. $\alpha$ diversity is the mean fraction of species present at a site, $\gamma$ diversity the fraction of species present anywhere in the system, and $\beta=\gamma/\alpha$; a species is present where $\rho_i>10^{-4}$. Grey cells mark parameters for which all realizations diverged. White lines show the analytic phase boundaries: the instability of the homogeneous state (solid) and the May bound $\sigma_\alpha=\sqrt2$ (dashed). $S=1000$, $L=80$. }
    \label{fig:1D_maps}
\end{figure}

\clearpage

\onecolumngrid
\vspace{5mm}
\begin{center}
    \large \textbf{Supplemental material}
\end{center}

\section{Dynamical Mean Field Theory (DMFT) derivation}

We here report the derivation of the DMFT equations via the cavity method, adapted from \cite{roy2019, garcialorenzana2024}.
The same can equivalently be done via the generating functional formalism \cite{galla2024}.
The starting point is the dynamics for $S \gg 1$ species, indexed from 1 to $S$:
\begin{align}
    \dot \rho_i =  \rho_i \left(1-\rho_i-\sum_j \alpha_{ij}\rho_j+ \zeta_i \right)+ D\nabla^2\rho_i - \Gamma\nabla \cdot \left( \rho_i \nabla^3 \rho_i \right) + \nabla \cdot \left( \rho_i\sum_j T_{ij} \nabla \rho_j\right) - \nabla \cdot \left(\rho_i \mathbf{u}_i\right) \label{eq:ecocrossdiff}
\end{align}
where we have added the perturbations $\zeta_i$ and $\mathbf{u}_i$ to enable computations of the response of each species to a change in its growth rate or drift velocity.
They will be taken to 0 at the end of the computation.

We recall that the two interaction matrices have mean and variance that scale with the inverse of the number of species, as:
\begin{align}
    \mathbb{E}[\alpha_{ij}]=\frac{\mu_\alpha}{S} && \mathbb{E}[T_{ij}]=\frac{\mu_T}{S}\\
    \Var[\alpha_{ij}]=\frac{\sigma_\alpha^2}{S} && \Var[T_{ij}]=\frac{\sigma_T^2}{S}
\end{align}
We also allow for correlations between opposite off-diagonal elements:
\begin{align}
    \Cov[\alpha_{ij}, \alpha_{ji}]=\gamma_\alpha\frac{\sigma_\alpha^2}{S} && \Cov[T_{ij}, T_{ji}]=\gamma_T\frac{\sigma_T^2}{S}
\end{align}
with $\gamma_\alpha, \gamma_T \in \left(-1, 1\right)$.
In addition, we allow corresponding elements of the two matrices to be correlated:
\begin{align}
    \Cov[\alpha_{ij}, T_{ij}]=r\frac{\sigma_\alpha\sigma_T}{S},
\end{align}
where $r \in [-1, 1]$.
Not any value of $\gamma_\alpha$, $\gamma_T$ and $r$ can be realized.
For simplicity, we assume $\gamma_\alpha=\gamma_T=\gamma$.
Finally, we must specify the correlation between transposed elements of the two matrices, $\Cov[\alpha_{ij},T_{ji}]$.
We take
\begin{align}
    \Cov[\alpha_{ij}, T_{ji}]=\gamma r\frac{\sigma_\alpha\sigma_T}{S}.
\end{align}
This form can be obtained, for instance, by constructing
$$T_{ij} = \frac{\mu_T}{S} + r \frac{\sigma_T}{\sigma_\alpha} (\alpha_{ij} - \frac{\mu_\alpha}{S}) + \sqrt{1-r^2} W_{ij}$$
with $W_{ij}$ a Gaussian random variable independent of $\alpha_{ij}$ with variance $\sigma_T^2/S$ and with the same symmetry $\gamma$.
Direct calculations indeed show $\mathbb{E}[T_{ij}]=\mu_T/S$, $\Cov[T_{ij},T_{ji}]=\gamma\sigma_T^2/S$ and $\Cov[\alpha_{ij},T_{ij}]=r\sigma_\alpha\sigma_T/S$.

Given initial conditions and the random matrices $\alpha_{ij}$ and $T_{ij}$,  Eq.~\eqref{eq:ecocrossdiff} determines the density of all species at all times.
We will call this solution $\rho_i^0(x, t)$.
We now add a new species with index 0 to the system, and sample its initial conditions and interactions independently of the rest of the system.
Since $\alpha_{ij}$ and $T_{ij}$ scale inversely with the number of species, the introduction of the new species is a small perturbation on the dynamics of all others when $S$ is large.
In other words, introducing $\rho_0$ perturbs all other species from their dynamical solution, $\rho_i(t) = \rho_i^0(t) + \delta \rho_i(t)$.
The equation of motion of our newly introduced species is then
\begin{equation}
    \dot \rho_0 = \rho_0 \left(1-\rho_0 - \sum_i \alpha_{0i} \left[ \rho_i^0 + \delta \rho_i \right] \right)+ D\nabla^2\rho_0  - \Gamma \nabla \cdot \left( \rho_0 \nabla^3 \rho_0 \right) + \nabla \cdot \left( \rho_0 \sum_i T_{0i} \nabla \left[ \rho_i^0+\delta \rho_i \right] \right),
\end{equation}
where the linear correction to each species' density is given by
\begin{align}
    \delta \rho_i(x,t) = - \int_{x', t'}\sum_j\left(\frac{\delta \rho_i(x,t)}{\delta \zeta_j(x',t')} \alpha_{j0} \rho_0(x',t')+T_{j0} \frac{\delta \rho_i(x,t)}{\delta \mathbf{u}_j(x',t')} \cdot \nabla \rho_0(x',t')\right).
\end{align}
$\frac{\delta \rho_i(x,t)}{\delta \zeta_j(x',t')}$ and $\frac{\delta \rho_i(x,t)}{\delta \mathbf{u}_j(x',t')}$ are the responses of species $i$ at position $x$ and time $t$ to a change in the growth rate or the drift velocity of species $j$ at position $x'$ and time $t'$, respectively.
Note that $\mathbf{u}_j$ is a vector, therefore $\frac{\delta \rho_i(x,t)}{\delta \mathbf{u}_j(x',t')}$ is also a vector whose $a^{th}$ component is $\frac{\delta \rho_i(x,t)}{\delta u_j^a(x',t')}$.

We can plug these corrections to the densities in the equation for $\rho_0$:
\begin{align*}
    \dot \rho_0 =&
    \rho_0 \left(
        1-\rho_0
        - \sum_i \alpha_{0i} \left[ \rho_i^0- \int_{x', t'} \sum_j \left(\frac{\delta \rho_i(x,t)}{\delta \zeta_j(x',t')} \alpha_{j0} \rho_0(x',t')+T_{j0} \frac{\delta \rho_i(x,t)}{\delta \mathbf{u}_j(x',t')} \cdot \nabla \rho_0(x',t')\right) \right]
    \right) \\
    +& D\nabla^2\rho_0  - \Gamma\nabla \cdot \left( \rho_0 \nabla^3 \rho_0 \right) + \\
    + &\nabla \cdot \left( \rho_0 \sum_i T_{0i}  \nabla \left[ \rho_i^0-\int_{x', t'}\sum_j \left( \frac{\delta \rho_i(x,t)}{\delta \zeta_j(x',t')} \alpha_{j0} \rho_0(x',t')+T_{j0} \frac{\delta \rho_i(x,t)}{\delta \mathbf{u}_j(x',t')} \cdot \nabla \rho_0(x',t')\right) \right] \right)
\end{align*}

The interaction terms are the sum of a large number of small, random contributions that are weakly correlated.
As such, their distribution is expected to converge to a Gaussian when $S\to\infty$, with their statistics fully determined by their mean and variance.
Let us consider for example $\sum_i \alpha_{0i}\rho_i^0$. $\alpha_{0i}$ and $\rho_i^0$ are independent by construction, giving us, at dominant order in $1/S$:
\begin{align}
    \mathbb{E}\left[\sum_i \alpha_{0i}\rho_i^0\right] = \mu_\alpha \mathbb{E}\left[\rho_i^0\right] &&
    \mathbb{E}\left[\sum_i \alpha_{0i}\rho_i^0(t)\sum_i \alpha_{0i}\rho_i^0(t')\right]_c = \sigma_\alpha^2 \mathbb{E}\left[\rho_i^0(t)\rho_i^0(t')\right]
\end{align}
For the term involving the ecological response function, we can show that the dominant contribution for large $S$ is \cite{roy2019}
\begin{align}
    \sum_i \alpha_{0i}\int_{x', t'}\sum_j\frac{\delta \rho_i(x,t)}{\delta \zeta_j(x',t')} \alpha_{j0} \rho_0(x',t') \sim \gamma \sigma_\alpha^2 \int_{x', t'}\mathbb{E}\left[\frac{\delta \rho_i(x,t)}{\delta \zeta_{i}(x',t')} \right] \rho_0(x',t')
\end{align}
Likewise, for the taxis part:
\begin{align}
    \mathbb{E}\left[\sum_i T_{0i}\rho_i^0\right] = \mu_T \mathbb{E}\left[\rho_i^0\right] &&
    \mathbb{E}\left[\sum_i T_{0i}\rho_i^0(t)\sum_i T_{0i}\rho_i^0(t')\right]_c = \sigma_T^2 \mathbb{E}\left[\rho_i^0(t)\rho_i^0(t')\right]
\end{align}
\begin{align}
    \sum_i T_{0i} \int_{x', t'} \sum_j \frac{\delta \rho_i(x,t)}{\delta \mathbf{u}_j(x',t')} T_{j0} \nabla \rho_0(x',t') \sim \gamma \sigma_T^2 \int_{x', t'}\mathbb{E}\left[\frac{\delta \rho_i(x,t)}{\delta \mathbf{u}_{i}(x',t')} \right] \cdot\nabla\rho_0(x',t')
\end{align}
If $r \neq 0$, the ecological and tactic interaction terms are correlated:
\begin{align}
    \mathbb{E}\left[\sum_i \alpha_{0i}\rho_i^0(t)\sum_i T_{0i}\rho_i^0(t')\right]_c = r\sigma_\alpha\sigma_T\ \mathbb{E}\left[\rho_i^0(t)\rho_i^0(t')\right]
\end{align}
If also $\gamma\neq 0$, we have two additional mixed terms
\begin{align}
    \sum_i \alpha_{0i}\int_{x', t'}\sum_j \frac{\delta \rho_i(x,t)}{\delta \mathbf{u}_j(x',t')} T_{j0} \nabla\rho_0(x',t') &\sim \gamma r \sigma_\alpha\sigma_T \int_{x', t'}\mathbb{E}\left[\frac{\delta \rho_i(x,t)}{\delta \mathbf{u}_{i}(x',t')} \right] \cdot\nabla \rho_0(x',t')\\
    \sum_i T_{0i}\int_{x', t'}\sum_j\frac{\delta \rho_i(x,t)}{\delta \zeta_j(x',t')} \alpha_{j0} \rho_0(x',t') &\sim \gamma r \sigma_\alpha\sigma_T \int_{x', t'}\mathbb{E}\left[\frac{\delta \rho_i(x,t)}{\delta \zeta_{i}(x',t')} \right]\rho_0(x',t').
\end{align}
The prefactor $\gamma r\sigma_\alpha\sigma_T$ comes from $\Cov[\alpha_{0i},T_{i0}]=\gamma r\sigma_\alpha\sigma_T/S$.

We define
\begin{align}
    h(x,t)=\mathbb{E}[ \rho_i(x,t)] &&
    C(x, x', t,t') = \mathbb{E}[ \rho_i(x, t)\rho_i(x', t')]\\
    R(x, x', t,t') =\mathbb{E}\left[\frac{\delta \rho_i(x,t)}{\delta \zeta_i(x',t')}\right] &&
    \chi(x, x', t,t') =\mathbb{E}\left[\frac{\delta \rho_i(x,t)}{\delta \mathbf{u}_i(x',t')}\right]
\end{align}
and we introduce two Gaussian noises $\xi_\alpha$, $\xi_T$, with correlations:
\begin{align}
    \langle \xi_\alpha(x, t)\xi_\alpha(x', t')\rangle =  C(x, x', t,t'), &&
    \langle \xi_{T}(x, t)\xi_{T}(x', t')\rangle = C(x, x', t,t'), &&
    \langle \xi_\alpha(x, t)\xi_{T}(x', t')\rangle = r C(x, x', t,t').
\end{align}
With these definitions, we can rewrite the dynamics for species 0 as:
\begin{align}
\begin{split}
       \dot \rho_0\sim& \rho_0 \left(1-\rho_0 - \mu_\alpha h -\sigma_\alpha \xi_\alpha + \sigma_\alpha^2\gamma \int_{x', t'}R(x,x',t,t')  \rho_0(x',t') + \sigma_\alpha\sigma_T\gamma r\int_{x', t'}\chi(x, x', t,t') \cdot\nabla \rho_0(x',t')\right) +\\+& D\nabla^2\rho_0 - \Gamma\nabla \cdot\left( \rho_0 \nabla^3 \rho_0 \right)+  \nabla\cdot\left(\rho_0 \nabla (\mu_{T} h+ \sigma_{T}  \xi_{T} )\right)-\\ -&\nabla\cdot\left(\rho_0 \gamma \sigma_{T}\nabla  \int_{x', t'}\left(\sigma_{T}\chi(x, x', t,t') \cdot\nabla \rho_0(x',t') + r\sigma_\alpha R(x,x',t,t')  \rho_0(x',t')\right)\right)   \label{eq:dyn_0}
\end{split}
\end{align}
This stochastic differential equation depends on the moments and response functions of the densities of the $S$ original species.
However, species $0$ is statistically equivalent to all the others, moments and response functions can therefore be self-consistently computed as averages over the effective process in Eq. \eqref{eq:dyn_0}.

Removing the 0 index, taking $\gamma=0$, separating the dynamical and static components of the noise, we obtain
\begin{align}
       \dot \rho = \rho \left(1-\rho - \mu_\alpha h -\sigma_\alpha \xi_\alpha \right) +& D\nabla^2\rho - \Gamma \nabla \cdot \left( \rho \nabla^3 \rho \right)+  \nabla \cdot \left(\rho \nabla (\mu_T h+ \sigma_T  \xi_T )\right)
\end{align}

\subsection{Unique fixed point}
If the system reaches a uniform fixed point, all gradient terms vanish, the response function depends only on space and time differences, and the Gaussian noise $\xi_{\alpha}$ becomes constant in space and time. The fixed point equation reads:
\begin{align}
    \rho^* \left(1-\rho^*  - \mu_\alpha h - \sigma_\alpha \xi_\alpha +\sigma_\alpha^2\gamma R_{int} \rho^*\right)=0
\end{align}
where $R_{int}=\int_{\Delta t, \Delta x} R(\Delta x, \Delta t)$.
There are two solutions: either $\rho^*=0$, i.e. the species is extinct, or
\begin{align}
    \rho^*=\frac{1  - \mu_\alpha h - \sigma_\alpha \xi_\alpha}{1- \sigma_\alpha^2\gamma R_{int} }
\end{align}
Linear stability analysis shows that the finite solution is stable if and only if it is positive, so that in the unique fixed point phase we can compactly write:
\begin{align}
    \rho^*=\max \left\{0, \frac{1  - \mu_\alpha h - \sigma_\alpha \xi_\alpha}{1- \sigma_\alpha^2\gamma R_{int} }\right\}
\end{align}
Since $\xi_{\alpha}$ is here just a Gaussian variable, with variance $\langle\xi_\alpha^2\rangle=\langle (\rho^*)^2\rangle=C_\infty$, the self-consistency conditions can be expressed as Gaussian integrals:
\begin{align}
    h=&\int_{-\infty}^{z^*} dz \frac{e^{-z^2/2}}{\sqrt{2\pi}}  \frac{1  - \mu_\alpha h - \sigma_\alpha z \sqrt{C_\infty}}{1- \sigma_\alpha^2\gamma R_{int} }\\
    C_\infty=&\int_{-\infty}^{z^*} dz \frac{e^{-z^2/2}}{\sqrt{2\pi}} \left(\frac{1  - \mu_\alpha h - \sigma_\alpha z \sqrt{C_\infty}}{1- \sigma_\alpha^2\gamma R_{int} }\right)^2\\
    R_{int}=&\int_{-\infty}^{z^*} dz \frac{e^{-z^2/2}}{\sqrt{2\pi}}  \frac{1 }{1- \sigma_\alpha^2\gamma R_{int} }
\end{align}
where $z^*= \frac{1-\mu_\alpha h}{\sigma_\alpha \sqrt{C_\infty}}$ is the value of the Gaussian variable $z$ for which the invasion growth rate becomes negative, and species go extinct.
These equations can easily be solved numerically. For $\gamma=0$, only the first two equations are needed.

We define the fraction of non-extinct species, or diversity, as:
\begin{align}
    \phi= \overline{\langle \theta (\rho^*)\rangle} = \int_{-\infty}^{z^*} dz \frac{e^{-z^2/2}}{\sqrt{2\pi}}
\end{align}

This is the correct solution in the unique fixed point phase, in which the system reaches a stable uninvadable equilibrium. In the multiple fixed points phase, in the presence of an extinction threshold, the system converges to one of many invadable fixed points, at which some species have a positive invasion growth rate ($1  - \mu_\alpha h - \sigma_\alpha \xi_\alpha>0$), but are still extinct.
No analytical prediction is available for which species survive in the fixed points that are typically reached by the dynamics, and hence for a closure on the fixed point moments.

\subsection{Instability condition for $\gamma \neq 0$}

\begin{figure*}
    \centering
    \includegraphics[width=0.6\linewidth]{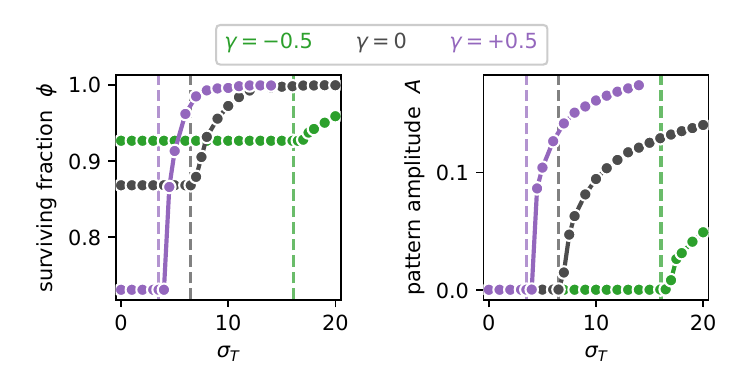}
    \caption{
    \textbf{Diversity and patterns for non-zero $\boldsymbol{\gamma}$.}
    (left) Surviving fraction $\phi$ and (right) pattern amplitude $A$ as functions of the heterogeneity of tactic interactions $\sigma_T$, for interaction reciprocity $\gamma = -0.5$ (green), $0$ (grey) and $+0.5$ (purple).
    $\phi$ is the fraction of the $S = 1000$ species whose spatially averaged density exceeds $10^{-4}$.
    The pattern amplitude is measured as $A =  \langle |\rho_i - \bar\rho_i| \rangle_{i,x}$, i.e. the mean absolute deviation of each species from its spatial mean, averaged over species.
    Both are time-averaged over $t \in [250, 500]$ and then averaged over three realizations of the interaction matrices.
    Dashed vertical lines mark the pattern-forming instability $\sigma_{T,c}$ predicted by DMFT for each $\gamma$ ($\sigma_{T,c} = 16.07,\ 6.51,\ 3.49$).
    Below onset, $\phi$ stays at its well-mixed value.
    Above onset it rises toward one as the patterns rescue species that are excluded in the uniform state.
    Increasing $\gamma$ lowers the onset, makes the transition sharper, and changes the dynamics from disordered traveling patterns at $\gamma = -0.5$ to nearly stationary stripes at $\gamma = +0.5$.
    Other parameters: $\sigma_\alpha = 0.75$, $\mu_\alpha = 5$, $r = 1$, $D = 1$.
    }
    \label{fig:placeholder}
\end{figure*}

We now generalize the linear stability analysis of the homogeneous fixed point (EM) to $\gamma\neq 0$.
We perturb the fixed point with a weak white environmental noise $\zeta(x,t)$, independent for each species, with $\langle\zeta(x,t)\zeta(x',t')\rangle=\epsilon\,\delta(x-x')\delta(t-t')$, $\epsilon\ll 1$, and linearize Eq.~\eqref{eq:dyn_0} around the density $\rho^*$ of a surviving species, $\rho=\rho^*+\delta\rho$.
At the homogeneous fixed point the response functions depend only on differences, $R(x-x',t-t')$ and they are related by $\chi(x-x',t-t')=-\nabla_xR(x-x', t-t')$.
The perturbation generates fluctuations $\delta\xi_\alpha$ and $\delta\xi_T$ of the noises, with correlations
\begin{align}
    \langle \delta\xi_\alpha(x, t)\delta\xi_\alpha(x', t')\rangle = \langle \delta\xi_T(x, t)\delta\xi_T(x', t')\rangle = \overline{\langle \delta\rho(x, t)\delta\rho(x', t')\rangle}, &&
    \langle \delta\xi_\alpha(x, t)\delta\xi_T(x', t')\rangle = r\,\overline{\langle \delta\rho(x, t)\delta\rho(x', t')\rangle}.
\end{align}
Since the $\zeta$ of different species are independent with zero mean, the fluctuations of $h$ are of order $S^{-1/2}$ and can be neglected.
Keeping the drift perturbation $\mathbf{u}$ to compute the response $\chi$, the linearized dynamics reads
\begin{align}
\begin{split}
    \partial_t\delta\rho =& \rho^*\left(-\delta\rho-\sigma_\alpha\delta\xi_\alpha+\zeta+\gamma\sigma_\alpha^2\int_{x',t'}R\,\delta\rho'+\gamma r\sigma_\alpha\sigma_T\int_{x',t'}\chi\cdot\nabla\delta\rho'\right)+D\nabla^2\delta\rho-\Gamma\rho^*\nabla^4\delta\rho\\
    &+\rho^*\sigma_T\nabla^2\delta\xi_T-\gamma\rho^*\sigma_T\nabla^2\int_{x',t'}\left(\sigma_T\chi\cdot\nabla\delta\rho'+r\sigma_\alpha R\,\delta\rho'\right)-\rho^*\nabla\cdot\mathbf{u},
\end{split}
\end{align}
where $R=R(x-x',t-t')$, $\chi=\chi(x-x',t-t')$ and $\delta\rho'=\delta\rho(x',t')$.
We Fourier transform in space and time ($\partial_t\to i\omega$, $\nabla\to i\mathbf{k}$).
Using $\tilde\chi(\mathbf{k},\omega)=-i\mathbf{k}\,\tilde R(k,\omega)$, setting $\mathbf{u}=0$ and collecting terms, the four response terms combine into a single one, proportional to $G(k)=\sigma_\alpha^2+2r k^2\sigma_\alpha\sigma_T+k^4\sigma_T^2$:
\begin{align}
    \delta\tilde\rho=\frac{\rho^*\left(\tilde\zeta-\tilde\eta\right)}{i\omega+L_k-\gamma\rho^*G(k)\tilde R(k,\omega)}, \label{eq:drho_gamma}
\end{align}
with $L_k=\rho^*(1+\Gamma k^4)+Dk^2$ and $\tilde\eta=\sigma_\alpha\delta\tilde\xi_\alpha+k^2\sigma_T\delta\tilde\xi_T$.
The response of a surviving species to $\zeta$ is the prefactor of $\tilde\zeta$; extinct species, with a negative invasion growth rate, do not respond at linear order.
Averaging over species, the response function is determined self-consistently by
\begin{align}
    \tilde R(k,\omega)=\phi\,\overline{\frac{\rho^*}{i\omega+L_k-\gamma\rho^*G(k)\tilde R(k,\omega)}}^{\,+}. \label{eq:R_gamma}
\end{align}
At $k=\omega=0$, $L_0=\rho^*$ and Eq.~\eqref{eq:R_gamma} reduces to the fixed point condition $R_{int}=\phi/(1-\sigma_\alpha^2\gamma R_{int})$, with $\tilde R(0,0)=R_{int}$.
Using $\overline{\langle|\tilde\eta|^2\rangle}=G(k)\,\overline{\langle|\delta\tilde\rho|^2\rangle}$ in Eq.~\eqref{eq:drho_gamma}, the second moment of the density fluctuations is
\begin{align}
    \overline{\langle|\delta\tilde\rho|^2\rangle}=\frac{\epsilon}{\frac{1}{\phi f_\gamma(k,\omega)}-G(k)}, &&
    f_\gamma(k,\omega)=\overline{\frac{(\rho^*)^2}{\left|i\omega+L_k-\gamma\rho^*G(k)\tilde R(k,\omega)\right|^2}}^{\,+}.
\end{align}
It diverges when
\begin{align}
    g(k,\omega)\equiv\phi\,G(k)\,f_\gamma(k,\omega)-1=0, \label{eq:stabilitycondition_gamma}
\end{align}
with $\tilde R(k,\omega)$ given by Eq.~\eqref{eq:R_gamma}: the homogeneous fixed point becomes unstable when $\max_{k,\omega}g(k,\omega)=0$.
For $\gamma\geq0$ the maximum is at $\omega=0$, where $\tilde R(k,0)$ is real, and the condition reduces to $ g(k,0)=0$.
For $\gamma=0$, $f_\gamma=f$ and we recover Eq.~\eqref{eq:stabilitycondition}.
At $k=0$, $f_\gamma(0,0)=(1-\gamma\sigma_\alpha^2R_{int})^{-2}$; combined with the fixed point condition on $R_{int}$, Eq.~\eqref{eq:stabilitycondition_gamma} gives $1-\gamma\sigma_\alpha^2R_{int}=1/(1+\gamma)$ and the well-mixed instability condition $\sigma_\alpha^2\phi(1+\gamma)^2=1$ \cite{bunin2017}.
For $\gamma<0$, finite $\omega$ modes can become unstable before $\omega=0$ ones, so the full $g(k,\omega)$ should be analyzed. Nevertheless, the difference between the $\omega\neq 0$ and $\omega=0$ instability lines only becomes significant at very negative $\gamma \lesssim -0.6$.

\begin{figure}
    \centering
    \includegraphics[width=\linewidth]{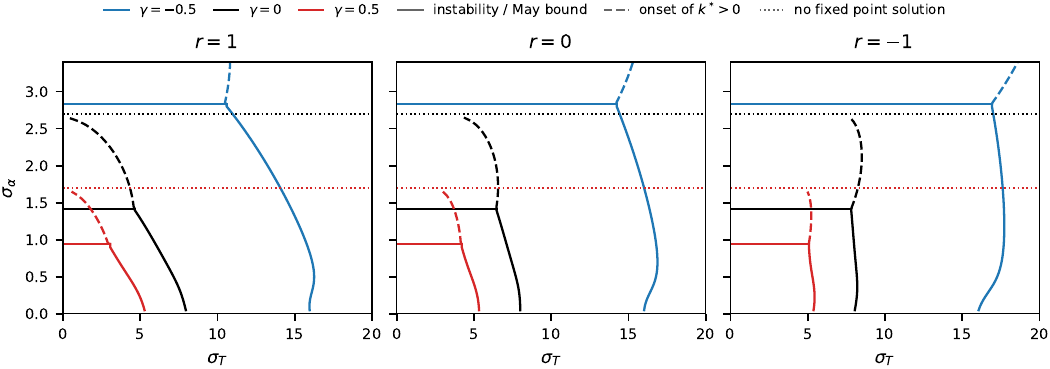}
    \caption{Phase diagram for various values of $r$ and $\gamma$.}
    \label{fig:phase_diagram_theory_gamma}
\end{figure}

The main effect of $\gamma$ is approximately an overall rescaling of both $\sigma_\alpha$ and $\sigma_T$ by a factor $\frac{1}{1+\gamma}$ (see Fig. \ref{fig:phase_diagram_theory_gamma}): $\gamma>0$ has a destabilizing effect on the fixed point.

\subsection{Growth rate of a perturbation}
An alternative way of deriving the instability condition is to compute the growth rate of a perturbation around the fixed point.

Linearizing around the homogeneous fixed point, a surviving species with abundance $\rho^*$
obeys, in Fourier space,
\begin{equation}
  \partial_t \delta\rho_{k} = -L_k\,\delta\rho_{k} - \rho^*\eta_k ,
  \ \ \,L_k = \rho^*\!\left(1+\Gamma k^4\right) + D k^2 ,
  \label{eq:linearized}
\end{equation}
where $\eta_k=\sigma_\alpha \xi^\alpha_k + k^2\sigma_T \xi^{T}_k$ is the effective
noise generated by the other species. Its correlations are determined self-consistently:
\begin{equation}
  \overline{\langle \eta_k(t)\eta_k(t')\rangle}
  = G(k)\, \overline{\langle \delta\rho_k(t)\,\delta\rho_k(t')\rangle},
\end{equation}
with $G(k)=\sigma_\alpha^2+2r\,k^2\sigma_\alpha\sigma_T+k^4\sigma_T^2$.
Solving Eq.~\eqref{eq:linearized} in Laplace space, $\delta\rho_k(z) = -\rho^*\eta_k(z)/(z+L_k)$, and averaging over the disorder, a growing mode $\propto e^{z t}$ exists if
\begin{equation}
  1 = \phi\, G(k)\,
  \overline{\frac{(\rho^*)^2}{\left(z + L_k\right)^2}}^{\,+} ,
  \label{eq:growthrate}
\end{equation}
where $\phi$ is the fraction of surviving species and $\overline{\,\cdot\,}^{+}$
the average over them (extinct species, with $\rho^*=0$, do not contribute).
The leading root of \eqref{eq:growthrate} is real, and corresponds to the growth rate $\lambda(k)$.

The homogeneous state becomes unstable when
$\max_k\lambda(k)=0$, i.e.\ when
\begin{equation}
   g(k) \equiv \phi\, G(k)\, \overline{\frac{(\rho^*)^2}{L_k^2}}^{\,+} - 1 = 0  .
  \label{eq:stabilitycondition}
\end{equation}
At $k=0$, $\overline{\frac{(\rho^*)^2}{L_k^2}}^{\,+}=1$ and Eq.~\eqref{eq:stabilitycondition} reduces to the May bound
$\sigma_\alpha^2\phi=1$; a finite-$k$ instability (patterns) appears when
$g(k)$ first vanishes at $k^*\neq 0$.

\section{Additional numerical results}

\subsection{Synchronization and diversity loss without taxis}
To ensure that the rapid synchronization and diversity loss observed for weak tactic interactions was not due to the regularizing $k^4$ term, we simulated the Lotka-Volterra dynamics without taxis and without the regularizing term ($\sigma_T=0$, $\Gamma=0$) in the high ecological heterogeneity phase ($\sigma_\alpha=2$) for various system sizes (spatial extension $L$ and number of species $S$) in 1 and 2 dimensions, with a local extinction threshold $\rho_{th}=10^{-6}$.
The dynamics reduces to:
\begin{align}
    \dot \rho_i =  \rho_i \left(1-\rho_i-\sum_j \alpha_{ij}\rho_j \right)+ D\nabla^2\rho_i \label{eq:vanillaLV}
\end{align}

Indeed the same rapid loss of richness is observed for $\Gamma=0$.

\begin{figure}[!t]
    \centering
    \includegraphics[width=0.7\linewidth]{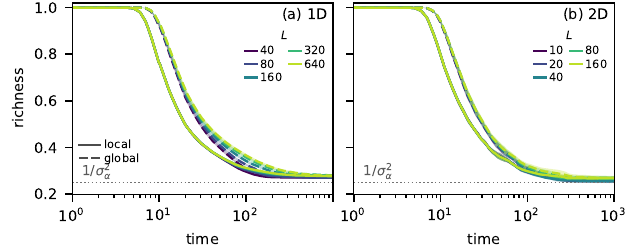}
    \caption{Mean local and global richness as a function of time, for different system sizes, in 1 and 2 dimensions.}
    \label{fig:sync_localrich}
\end{figure}

\begin{figure}[!t]
    \centering
    \includegraphics[width=0.7\linewidth]{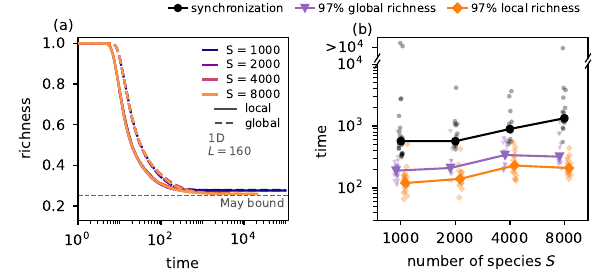}
    \caption{Decay of richness for different number of species $S$ in 1D without taxis and without the regularizing term ($\sigma_T=0$, $\Gamma=0$, $\sigma_\alpha=2$, $L=160$).
(a) Mean local (solid) and global (dashed) richness versus time for $S=1000$, 2000, 4000 and 8000. The dashed gray line is the May bound $1/\sigma_\alpha^2$.
(b) Synchronization time and time to reach 97\% of the final global and local richness drop versus $S$. Faint symbols are single realizations and lines are medians; realizations that had not synchronized by $t=10^4$ are shown in the top strip.}
    \label{fig:sync_vs_S}
\end{figure}

\begin{figure}[!t]
    \centering
    \includegraphics[width=0.9\linewidth]{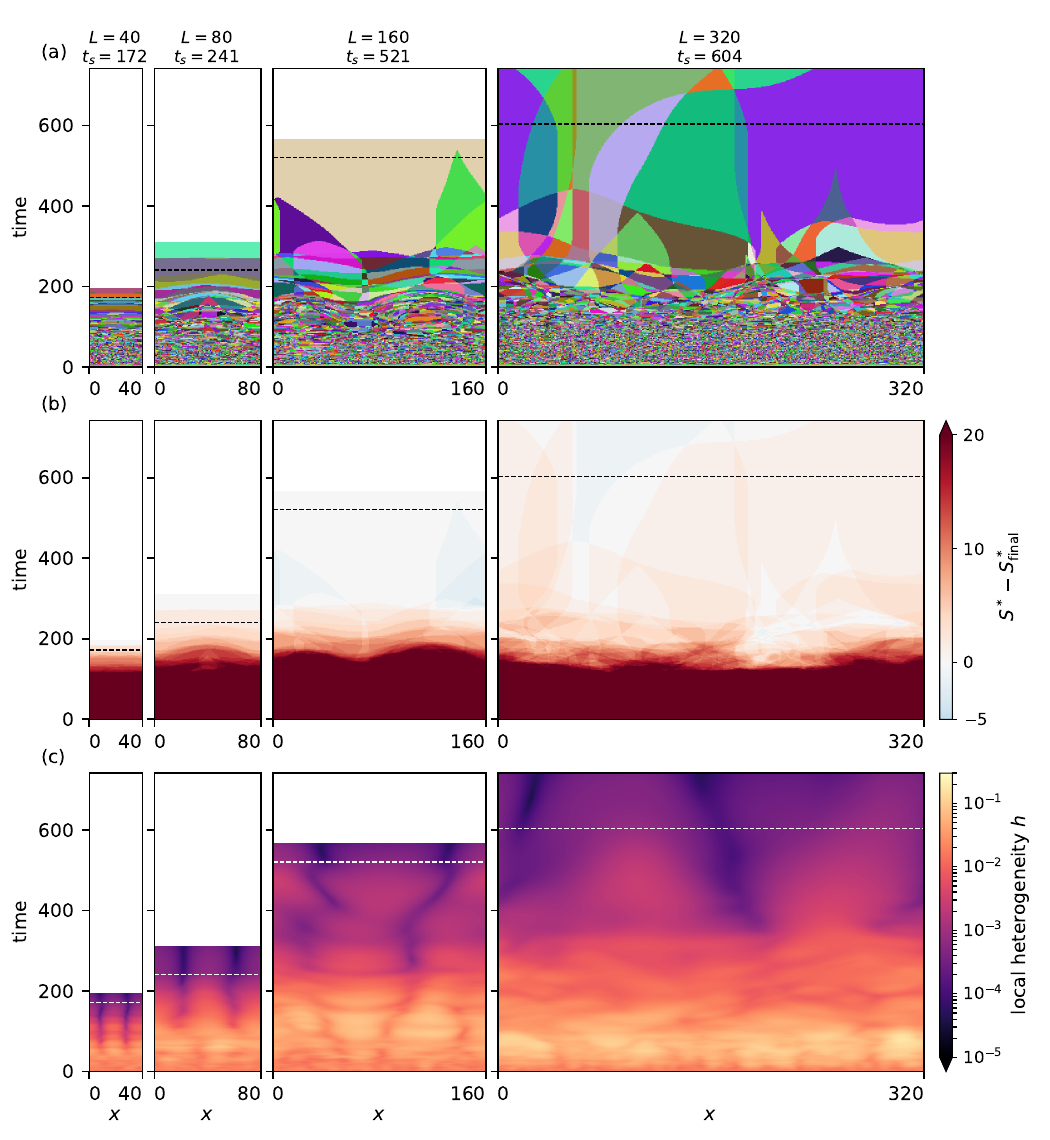}
    \caption{Space-time dynamics of synchronization in 1D without taxis and without the regularizing term ($\sigma_T=0$, $\Gamma=0$, $\sigma_\alpha=2$, $S=1000$), for system sizes $L=40$, 80, 160 and 320 (one typical run per size).
(a) Local community composition: each site is colored by its set of surviving species ($\rho_i\geq10^{-6}$), with one random color per distinct set.
(b) Local number of surviving species relative to its final value, $S^*(x,t)-S^*_\mathrm{final}$.
(c) Local heterogeneity, $h(x,t)=\langle|\rho_i(x,t)-\langle\rho_i\rangle_x|\rangle_i$, whose spatial average is the pattern amplitude.
Dashed lines mark the synchronization time $t_s$, defined as the time at which $\langle h\rangle_x<10^{-3}$. All panels share the same scale in $x$ and $t$.}
    \label{fig:kymo1d_composition}
\end{figure}

\begin{figure}[!t]
    \centering
    \includegraphics[width=0.9\linewidth]{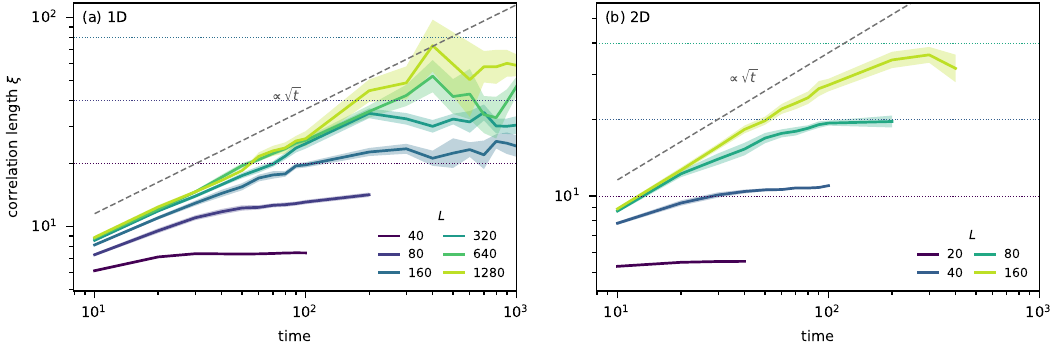}
    \caption{Correlation length of density fluctuations versus time in 1D (a) and 2D (b), without taxis and without the regularizing term ($\sigma_T=0$, $\Gamma=0$, $\sigma_\alpha=2$, $S=1000$), for different system sizes $L$.
    $\xi$ is the distance at which the species-averaged correlation function $C(r)$ falls below $C(0)/e$.
    Lines show geometric means over realizations, and shaded regions the standard error. Only realizations that have not yet synchronized are included: times at which $C(0)$ has decayed below $10^{-2}$ of its maximum are discarded.
    Dotted lines: $L/2$, the largest measurable $\xi$.
    Dashed line: guide $\propto\sqrt{t}$.}
    \label{fig:xi_sync}
\end{figure}

The most striking observation is that the decay of local richness is basically independent of system size (Fig. \ref{fig:sync_localrich}-\ref{fig:sync_vs_S}): starting from independent random compositions, species quickly go locally extinct, and by $t\approx 200$ every site is within a few species of its final richness (Fig. \ref{fig:kymo1d_composition}b).
At this point the composition can still be heterogeneous in space, with different local communities harboring different sets of species.
The rest of the dynamics is a coarsening of low-diversity communities: domains of identical composition grow and merge (Fig.~\ref{fig:kymo1d_composition}a), and density differences between sites decay until the system synchronizes at $t_s$.
Accordingly, the correlation length of density fluctuations grows in the same way for all system sizes, roughly as $\sqrt{t}$, in both 1D and 2D, and saturates when it becomes comparable to $L$ (Fig.~\ref{fig:xi_sync}).
The system size therefore sets only the time at which coarsening ends, not the local dynamics.
In an infinite system, global synchronization would never be complete, but locally one would observe the same rapid loss of diversity followed by the coarsening of low-diversity communities.
This is very different from what happens in a fully-connected spatial network, where the local diversity remains well above the May bound until rare fluctuations (exponentially rare in the number of sites) lead to the extinction of single species one by one \cite{roy2020, pearce2020}.
The situation could be different in a finite-dimensional version of the related model considered in \cite{pearce2020} (see also footnote \cite{Note2}), or in the unrealistic case in which species densities are allowed to reach arbitrarily small values ($\rho_{th}=0$).


\subsection{Only taxis}
\begin{figure}[H]
        \centering
    \includegraphics[width=0.5\linewidth]{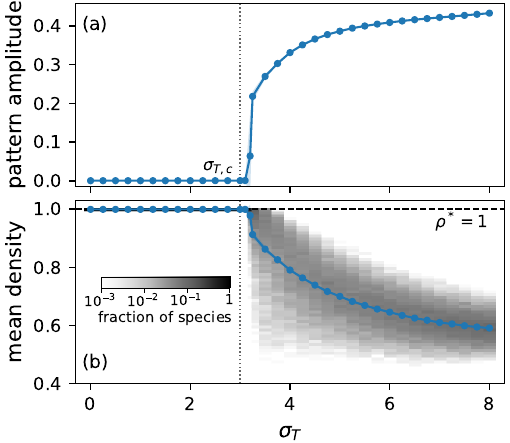}
    \caption{Pattern amplitude and mean density as a function of $\sigma_T$, without ecological interactions ($\mu_\alpha=\sigma_\alpha=0$).}
    \label{fig:pattern_amp_noeco}
\end{figure}
Without ecological interactions ($\mu_\alpha=\sigma_\alpha=0$), the homogeneous state $\rho^*=1$ becomes unstable at $\sigma_T^*=D+2\sqrt{\Gamma}=3$, as predicted (Fig.~\ref{fig:pattern_amp_noeco}).
All species survive, but the mean density of every single species falls below 1, as required by Eq.~\eqref{eq:meanrho_stationary_noEco}.

\subsection{1D}
\begin{figure}[!t]
    \centering
    \includegraphics[width=\linewidth]{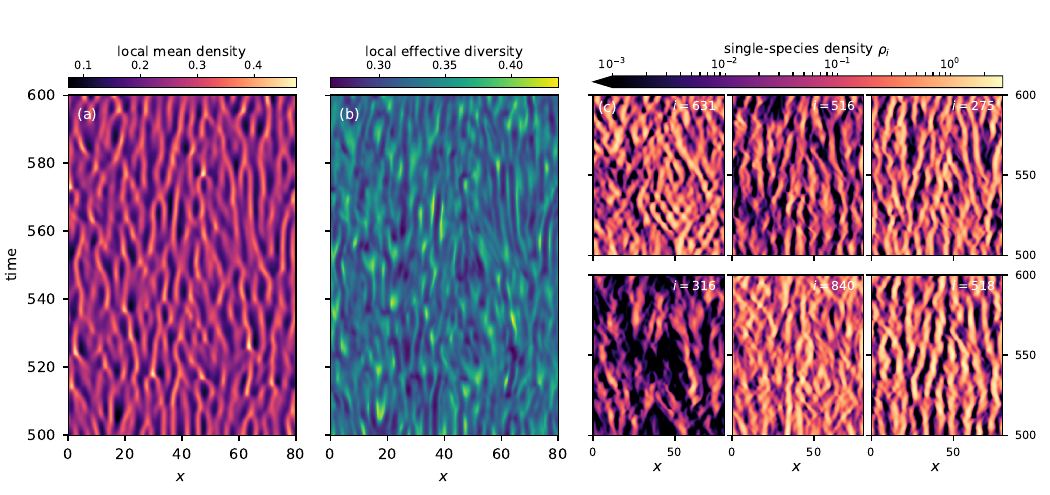}
    \caption{Local mean density, local effective diversity and local density of 6 randomly chosen species across time, in 1D simulations.
    }
    \label{fig:kymo1d}
\end{figure}

The patterned state in 1D has the same features as in 2D (Fig.~\ref{fig:meanrhodiv}).
Figure~\ref{fig:kymo1d} shows the local mean density, the local effective diversity and the densities of single species over 100 time units in the steady state ($\sigma_\alpha=2$, $\sigma_T=6$, $r=1$).
Patterns continuously form, move and merge rather than settling into a stationary profile.
High-density regions have low diversity, and the density of a single species fluctuates over several decades in space and time.

\subsection{Macroecological patterns}
\begin{figure}[h]
    \centering
    \includegraphics[width=\linewidth]{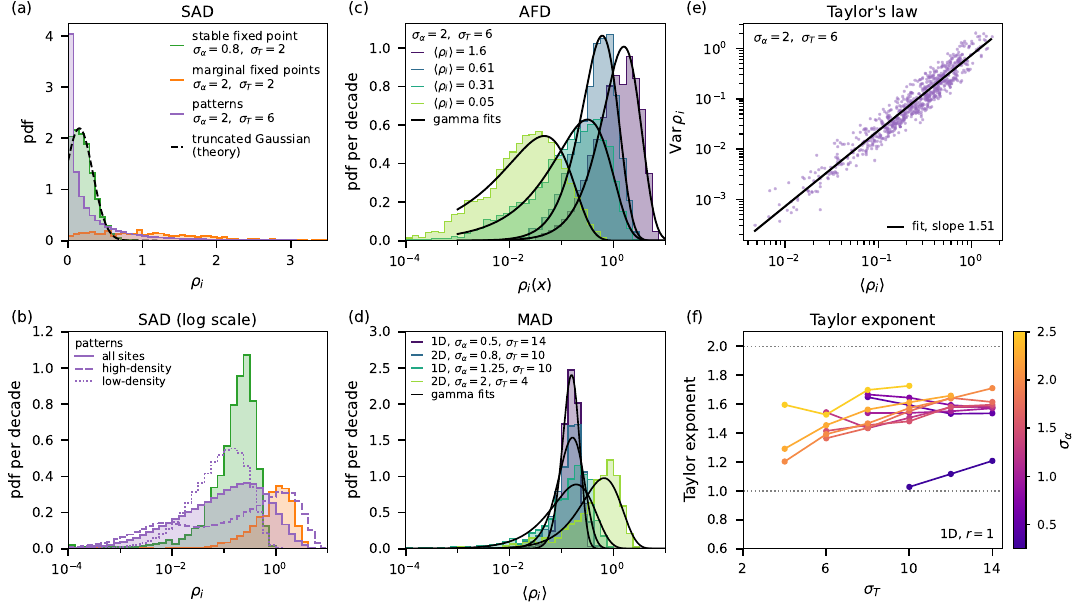}
    \caption{(a) Species Abundance Distributions (SAD) in the various phases. (b) Same, in log-scale, with also the SAD averaged only on high and low density sites for the patterned phase. Species with $\rho_i<10^{-4}$ are not shown, each histogram is normalized to the fraction of species with $\rho_i>10^{-4}$. (c) Distributions of densities of single species across space (or Abundance Fluctuations Distribution, AFD) of 4 representative species with different mean densities. (d) Mean Abundance Distribution (MAD) for 4 parameter values. (e) Taylor's law for $\sigma_\alpha=2$, $\sigma_T=6$. (f) Taylor exponent versus $\sigma_T$ at various $\sigma_\alpha$. 2D simulations unless specified.}
    \label{fig:macroecology}
\end{figure}

Figure~\ref{fig:macroecology} compares the abundance statistics of the different phases.
At the stable fixed point, the species abundance distribution (SAD) follows the truncated Gaussian predicted by DMFT, and it is similarly concentrated at the marginal fixed points.
In the patterned phase it spreads over several decades (a, b): high-density sites are dominated by a few abundant species, while low-density sites host many species at low abundance.
The distribution of a single species' density across space (AFD, c) and the distribution of space-averaged densities (MAD, d) are both well fitted by gamma distributions.
The spatial variance of each species' density scales as a power of its mean (Taylor's law, e), with an exponent typically between 1.3 and 1.7 (f).

\section{Numerics}
Simulations are performed using a pseudospectral solver with a first order, implicit-explicit (IMEX) Euler scheme.
We work exclusively with periodic boundary conditions.
Under the IMEX time-stepping routine, stiff, linear terms of the equations of motion are treated implicitly, and non-linear terms (and non-stiff linear terms) are treated explicitly.

The only linear terms in our equation of motion are the linear growth term and the bare diffusion term, $D \nabla^2 \rho_i$.
The purpose of an implicit solver is to raise the size of a time step, $\Delta t$, that can be taken without compromising the stability of the solver.
While increasing $\Delta t$ affects the accuracy of the linear growth term, its stability is unaffected (in fact it is always unstable).
Thus, we treat the growth term explicitly, in conjunction with its stabilizing quadratic terms, and only treat the diffusion implicitly.
In short, we split our equation of motion as
\begin{align}
    \dot{\rho}_i(\mathbf{x}, t) &= D\nabla^2 \rho_i + N_i(\vec{\rho}) \\
    \text{with } N_i(\vec{\rho}) &= \rho_i \left( 1 - \rho_i - \sum_j \alpha_{ij} \rho_j \right) - \nabla\cdot \left( -\rho_i \sum_j T_{ij} \nabla\rho_j + \Gamma \rho_i \nabla^3 \rho_i \right).
\end{align}
We treat diffusion implicitly, and we treat $N_i(\vec{\rho})$ explicitly.

Writing the Fourier transform of a function $f(x, t)$ as $\mathcal{F}[f(\mathbf{x}, t)] \equiv \hat{f}(\mathbf{k}, t) = \int \exp(-i\mathbf{k} \cdot \mathbf{x}) f(\mathbf{x}, t) \,  d\mathbf{x}$, we transform to
\begin{equation}
\label{eq:eom_fourier}
    \dot{\hat{\rho}}_i(\mathbf{k}, t) = -k^2 D \hat{\rho}_i(\mathbf{k}, t) + \hat{N}_i(\vec{\rho}).
\end{equation}
where $\hat{N}_i(\vec{\rho}) = \mathcal{F}[N_i(\vec{\rho})]$ is computed pseudospectrally, i.e. all products are taken in real space and derivatives taken in Fourier space.

To discretize in time, we will write $\hat{\rho}_i(\mathbf{k}, t) = \hat{\rho}_i(\mathbf{k}, n \Delta t) = \hat{\rho}_i^n$, leaving the wavevector $\mathbf{k}$ implicit as all terms are evaluated at the same values of $\mathbf{k}$.
Writing the discretized version of Eq.~\eqref{eq:eom_fourier},
\begin{align*}
    \dfrac{\hat{\rho}_i^{n+1} - \hat{\rho}_i^n}{\Delta t} &= -Dk^2 \hat{\rho}_i^{n+1} +  \hat{N}_i^n.
\end{align*}
Following previous work~\cite{Zhu1999,Mao2019,sahoo2025}, we regularize the stiff $k^4$ term in $\hat{N}_i^n$ by subtracting $A k^4 \hat{\rho}_i^{n+1}$ from the implicit part and adding $A k^4 \hat{\rho}_i^n$ to the explicit part.
The value for the constant $A$ is found empirically.

Solving for the densities at the next time-step, we have
\begin{align*}
     \dfrac{\hat{\rho}_i^{n+1} - \hat{\rho}_i^n}{\Delta t} &= \left( -D k^2 - A k^4 \right) \hat{\rho}_i^{n+1} +  \left( \hat{N}_i^n + A k^4 \hat{\rho}_i^n \right) \\
     \Rightarrow \hat{\rho}_i^{n+1} &= \dfrac{\hat{\rho}_i^n + (\hat{N}_i^n + A k^4 \hat{\rho}_i^n)\Delta t}{1 + \left(Dk^2 + Ak^4 \right)\Delta t}.
\end{align*}

After each time step, the densities are transformed back to real space and negative values (arising from truncation error) are set to zero.
Every $\tau$ time units, we also impose local extinction.
For some density threshold $\rho_{\rm th}$, we set $\rho_i(\mathbf{x}) \to 0$ wherever $\rho_i(\mathbf{x}) \le \rho_{\rm th}$.

\begin{table}[h]
\centering
\caption{
\textbf{Simulation parameters.}
Unless specified otherwise in the figure caption, all simulations share the following numerical and dynamical parameters.
The interaction statistics $(\sigma_\alpha, \sigma_T, r)$ are varied over the full grid shown, with three independent realizations of the interaction matrices $(\alpha_{ij}, T_{ij})$ per parameter combination.
Initial densities are $\rho_i(\mathbf{x}, 0) = \bar\rho_0 + \delta\rho_0\,\xi_i(\mathbf{x})$, with $\xi_i(\mathbf{x})$ drawn uniformly from $[-1, 1]$ at each grid point and shifted to have zero spatial mean.
}
\label{tab:sim_params}
\begin{tabular}{l c l}
\toprule
    \textbf{Parameter} & \textbf{Symbol} & \textbf{Value} \\
    \multicolumn{3}{l}{\hrulefill \textit{ Domain and discretization} \hrulefill} \\
    Spatial dimension & $d$ & $1$ $(2)$ \\
    System size & $L$ & $80$ ($[40, 40]$) \\
    Grid points & $N$ & $256$ ($[64, 64]$) \\
    Time step & $\Delta t$ & $5\times10^{-5}$ \\
    Total simulation time & $T$ & $500$ \\
    Stabilization constant & $A$ & $10$ \\
    \multicolumn{3}{l}{\hrulefill \textit{ Dynamics} \hrulefill} \\
    Number of species & $S$ & $1000$ \\
    Diffusion coefficient & $D$ & $1$ \\
    Surface tension & $\Gamma$ & $1$ \\
    Extinction threshold & $\rho_{\rm th}$ & $10^{-6}$ \\
    Extinction interval & $\tau$ & $0.1$ \\
    \multicolumn{3}{l}{\hrulefill \textit{ Interactions} \hrulefill} \\
    Mean of $\alpha_{ij}$ & $\mu_\alpha$ & $5$ \\
    Mean of $T_{ij}$ & $\mu_T$ & $0$ \\
    Std. Dev. of $\alpha_{ij}$ & $\sigma_\alpha$ & varies \\
    Std. Dev. of $T_{ij}$ & $\sigma_T$ & varies \\
    $\mathrm{Corr}[\alpha_{ij}, T_{ij}]$ & $r$ & varies \\
    $\mathrm{Corr}[\alpha_{ij},\alpha_{ji}] = \mathrm{Corr}[T_{ij}, T_{ji}]$ & $\gamma$ & varies \\
    Realizations & --- & $3$ \\
    \multicolumn{3}{l}{\hrulefill \textit{ Initial conditions} \hrulefill} \\
    Mean initial density & $\bar\rho_0$ & $0.2$ \\
    Perturbation amplitude & $\delta\rho_0$ & $0.02$ \\
\bottomrule
\end{tabular}
\end{table}

\end{document}